\documentclass[11pt,a4paper]{article}
\usepackage[utf8]{inputenc}
\usepackage[T1]{fontenc}
\usepackage{mathpazo,amsmath,amssymb,amsthm,mathtools}
\usepackage[scaled=.91]{helvet}
\usepackage{upquote,courier,booktabs,xcolor,microtype,enumitem,fancyhdr,titlesec,cite}
\usepackage[a4paper,left=25mm,right=25mm,top=24mm,bottom=24mm,headheight=15pt,headsep=13pt]{geometry}
\definecolor{ink}{HTML}{173551}
\definecolor{link}{HTML}{00635F}
\usepackage[colorlinks=true,urlcolor=link,linkcolor=link,citecolor=link,bookmarksnumbered=true]{hyperref}
\hypersetup{pdftitle={Device-independent quantum key distribution from bound entanglement},
pdfauthor={Tamás Vértesi},pdfsubject={Quantum information and quantum cryptography},
pdfkeywords={Device-independent quantum key distribution, bound entanglement, Bell nonlocality, revised Peres conjecture}}
\titleformat{\section}{\large\sffamily\bfseries\color{ink}}{\thesection}{.75em}{}
\titleformat{\subsection}{\normalsize\sffamily\bfseries\color{ink}}{\thesubsection}{.7em}{}
\titleformat{\subsubsection}{\normalsize\sffamily\bfseries}{\thesubsubsection}{.7em}{}
\titleformat{\paragraph}[runin]{\normalsize\bfseries}{}{0pt}{}
\titlespacing*{\section}{0pt}{13pt plus 3pt minus 2pt}{5pt}
\titlespacing*{\subsection}{0pt}{10pt plus 2pt minus 2pt}{4pt}
\titlespacing*{\paragraph}{0pt}{7pt}{6pt}
\setlist{itemsep=2pt,topsep=4pt,leftmargin=1.65em}
\newtheorem{theorem}{Theorem}
\newtheorem{lemma}[theorem]{Lemma}
\newtheorem{corollary}[theorem]{Corollary}
\newtheorem{proposition}[theorem]{Proposition}
\theoremstyle{definition}
\theoremstyle{remark}
\newcommand{\tr}{\operatorname{Tr}}
\newcommand{\Id}{\mathbb I}
\newcommand{\E}{\mathbb E}
\newcommand{\eps}{\varepsilon}
\newcommand{\Kseq}{K_{\rm DI}^{\rm seq}}
\newcommand{\Kafl}{K_{\rm DI}^{\rm AFL}}

\newcommand{\wt}{\widetilde U}
\newcommand{\loss}{\mathcal L}
\newcommand{\gain}{\mathcal G}
\newcommand{\ec}{h_{\rm ec}}
\newcommand{\cS}{\mathcal S}
\newcommand{\cH}{\mathcal H}
\newcommand{\cN}{\mathcal N}
\newcommand{\supp}{\operatorname{supp}}
\newcommand{\ii}{\mathrm i}
\newcommand{\ax}[1]{\href{https://arxiv.org/abs/#1}{arXiv:#1}}
\newcommand{\doiLink}[1]{\href{https://doi.org/#1}{doi:#1}}
\begin{document}
\thispagestyle{plain}
\begin{center}
{\fontsize{19.5}{23}\selectfont\color{ink}\bfseries Device-independent quantum key distribution\\[2pt] from bound entanglement\par}
\vspace{10pt}
{\large Tam\'as V\'ertesi\par}
\vspace{3pt}
{\small HUN-REN Institute for Nuclear Research, PO Box 51, H-4001 Debrecen, Hungary\par}
\end{center}
\begin{abstract}
We show that a rank-four bound entangled state of two qutrits with
positive partial transpose (PPT) yields a device-independent secret key.
Bob privately chooses one of three binary measurements in each generation
round. Three nearly forbidden coincidences bound Eve's information about
his noisy bit. A smooth min-entropy bound for a sample drawn after the
last measurement accounts for leakage from public announcements.
The asymptotic key rate is positive against arbitrary sequential quantum
strategies in isolated laboratories. This refutes the operational form of the revised Peres conjecture proposed by Arnon-Friedman and Leditzky. For the same correlations, the capacity
questions for fixed generation inputs and for private inputs with
unrestricted joint block measurements remain open. We also obtain a
positive one-sided key rate for a member of the PPT family of Moroder
et al.
\end{abstract}
\noindent{\small\raggedright\textbf{Keywords.} Device-independent quantum key distribution, bound entanglement, Bell nonlocality, \mbox{revised Peres conjecture}.\par
\par}

\medskip
\noindent{\small\textbf{Use of AI tools.}
The author identified the problem and guided the research. ChatGPT 6.3 Astra
devised the protocol and developed the proof refuting the operational form
of the revised Peres conjecture. It also wrote the verification routines,
drafted the manuscript, and revised it in response to the~author's~feedback.\par
\noindent I would describe the path to the disproof in four stages.\par
\noindent (i) The starting point was the familiar two-qutrit PPT state~\cite{vb}
whose Bell correlations refute the original Peres conjecture and certify
device-independent randomness for Bob.\par
\noindent (ii) Could these correlations also yield a secret key? Repeating
Arnon-Friedman and Leditzky's \mbox{calculation}~\cite{af} confirmed that the raw
single-round Devetak--Winter expression was negative for all five~sender~settings.\par
\noindent (iii) A promising lead came from the PPT family of Moroder et al.~\cite{mor}.
For one member, Bob's trusted local filter enabled one-sided device-independent
key generation at a positive rate.\par
\noindent (iv) The final step was to dispense with trusted filtering. With
the honest source supplying the filtered state directly, the fully
device-independent protocol achieves a positive key rate against sequential
quantum attacks.\par}

\begingroup
\linespread{1.00}\selectfont
\setlength{\abovedisplayskip}{6pt plus 2pt minus 1pt}
\setlength{\belowdisplayskip}{6pt plus 2pt minus 1pt}
\setlength{\belowdisplayshortskip}{4pt plus 1pt minus 1pt}
\section{Introduction}\label{sec:intro}
\subsection{How a Bell pair can give a secret bit}
Suppose an honest source distributes two qubits in the pure state
\[
 |\Phi^+\rangle=\frac{|00\rangle+|11\rangle}{\sqrt2}.
\]
If both parties measure the Pauli observable $Z$, they obtain the same fair bit. If they know that their joint state is pure, any external system is independent of it. In a device-independent experiment they have no such guarantee. A source could send two copies of a classical bit known to an eavesdropper, Eve, and reproduce the entire $Z,Z$ table. What additional data can distinguish these two situations?

Following the idea of testing a Bell inequality in quantum key distribution~\cite{bell,ekert,chsh}, let the honest observables be
\begin{equation}\label{eq:qubit}
 A_0=Z,\qquad A_1=X,\qquad B_0=(Z+X)/\sqrt2,\qquad
 B_1=(Z-X)/\sqrt2,\qquad B_2=Z .
\end{equation}
Here $Z$ assigns opposite signs to $|0\rangle,|1\rangle$ and $X$ interchanges these vectors. Each result is a sign, $+1$ or $-1$. Since $\langle Z\otimes Z\rangle=\langle X\otimes X\rangle=1$ and the crossed terms vanish, the mean products are
\[
 \big(\langle A_x B_y\rangle\big)_{x,y}
 =\begin{pmatrix}
  1/\sqrt2&1/\sqrt2&1\\
  1/\sqrt2&-1/\sqrt2&0
 \end{pmatrix}.
\]
The first two columns give the Clauser--Horne--Shimony--Holt (CHSH) value
\[
 S_{\rm CHSH}=\langle A_0(B_0+B_1)+A_1(B_0-B_1)\rangle=2\sqrt2 ,
\]
above the local bound of 2. Alice uses the same $A_0$ for the CHSH test and the key.

Here is a short argument for secrecy. In an arbitrary realization we may dilate binary observables to reflections on common enlarged local spaces. Products between different parties include identity factors on the remaining systems. Set
\[
 C_A=[A_0,A_1]/(2\mathrm i),\quad C_B=[B_0,B_1]/(2\mathrm i),\quad
 \mathcal B=A_0(B_0+B_1)+A_1(B_0-B_1).
\]
The identity $\mathcal B^2=4(I+C_A C_B)$ implies
$\langle C_A C_B\rangle\ge S_{\rm CHSH}^2/4-1$. For any binary guessing observable $G$ on Eve, $A_0G$ and $C_A C_B$ are anticommuting Hermitian contractions. The square of a real linear combination is bounded by the sum of the squared coefficients times the identity. Consequently
\begin{equation}\label{eq:anti}
 \langle A_0G\rangle^2+\langle C_A C_B\rangle^2\le1 .
\end{equation}
At $S_{\rm CHSH}=2\sqrt2$ this forces $\langle A_0G\rangle=0$ for every $G$. Thus the two subnormalized states of Eve associated with Alice's outcomes are identical. The $A_0$ bit is uniform and secret. Agreement follows from the separately observed $\langle A_0B_2\rangle=1$, the top right entry of the table. The CHSH value is independent of $B_2$.

This single-round argument leaves statistical fluctuations and memory to be addressed. Positive rates for the Bell pair are well established~\cite{acin,pironio09,DFR,AFRV}. Appendix~\ref{sec:qubit} proves $\Kseq>0$ for this example using a robust form of~\eqref{eq:anti} and the same sampling lemma and security criterion as for the PPT source.

\subsection{The question for bound entanglement}
Can two devices certify secret bits even when the honest source has zero distillable entanglement? A bipartite state $\rho$ has positive partial transpose if $\rho^{T_B}\succeq0$~\cite{peres96}. PPT states remain PPT under tensor powers and local operations with classical communication. They cannot be distilled into Bell pairs~\cite{hhh98}. With characterized devices, the existence of bound entangled states with distillable secret key is known~\cite{hhho,private}. The additional difficulty here is that the observed probabilities must certify secrecy for every quantum implementation compatible with the experimental timing and laboratory isolation.

The Bell-pair argument above encounters an immediate obstruction. A PPT state cannot violate CHSH~\cite{ww,masanes}. Indeed, applying the bound from $\mathcal B^2$ to the partially transposed state and Bob's transposed observables reverses the sign of $\langle C_A C_B\rangle$ while preserving the CHSH value. The two bounds give $S_{\rm CHSH}^2\le4$. Local dilations preserve PPT.

Peres conjectured that bound entanglement would admit a local description in Bell experiments~\cite{peres99}. V\'ertesi and Brunner found a two-qutrit PPT state violating a Bell inequality and certifying device-independent randomness~\cite{vb}. Other constructions followed~\cite{yu,pv}. Agreement and secrecy together pose a stronger requirement than local randomness. In particular, Bell nonlocality alone is insufficient for several standard key distribution protocols~\cite{farkas}. Upper bounds on device-independent key rates have been developed in Refs.~\cite{cfh,af,kaur}. Arnon-Friedman and Leditzky conjectured that bound entanglement cannot yield key by any device-independent quantum key distribution (DIQKD) protocol~\cite[Conjecture~11]{af}. The QIQCOP Zoo asks the corresponding operational question for PPT states~\cite{zoo}.

We give a sequential DIQKD protocol with a positive rate for an honest PPT entangled source. Only the honest realization needs to be PPT. Security must hold even when the devices use a different state of arbitrary dimension. Section~\ref{sec:scope} distinguishes this result from two questions about the key capacity of a correlation, one concerning the generation inputs and the other concerning the timing of the measurements.

\subsection{One-sided key from the Moroder family}
Moroder, Gittsovich, Huber and G\"uhne demonstrated Einstein--Podolsky--Rosen
steering in a family of two-qutrit PPT states~\cite{mor}. They asked whether
``this bound entangled state'' could yield a secret key in a semidevice-independent
protocol~\cite[p.~050404-5]{mor}. We consider the one-sided setting in which
Bob's quantum operations are trusted and Alice's device is
uncharacterized~\cite{branc}. Steering alone does not quantify Eve's
information about a prospective key bit.

Corollary~\ref{cor:moroder} gives a positive rate for the family member with
$m_1\simeq1.1180\cdot10^{-11}$ and $m_2\simeq0.44721$. The example with
the largest reported steering violation, highlighted in Fig.~2 of
Ref.~\cite{mor}, has $(m_1,m_2)=(0.2162,0.4363)$. Our argument leaves
its key rate open.

Alice can use the two original bases, merging two outcomes of one basis.
Bob filters his qutrits and announces the successes before either party
chooses a measurement. The rate per original pair is positive even when
we count all failures and include the announcement in Eve's information.
If the honest source supplies the state on the successful branch directly,
neither device needs to be characterized. The choice of key measurement
still matters. Appendix~\ref{sec:axis} shows that a natural extra measurement
on Bob's side can have a preassigned answer even with the Bell data fixed.

\subsection{What replaces the Bell-pair argument?}
Alice's rare binary outcome predicts a click with high probability for each of Bob's three questions. Each outcome of Alice's other measurement rules out one of these clicks. For any event in a measurement by Eve, we bound the joint probability of that event and a click using the original coincidence probabilities and the probability of the event. This bounds Eve's ability to distinguish a click from a no-click when Bob keeps his question private. We do not assume that each conditional branch violates a Bell inequality.

The private question by itself does not ensure agreement. We choose local acceptance probabilities and add noise to Bob's bit so that Alice gains a small predictive advantage on her rare outcome. Five discrimination bounds suffice to make Eve's maximum entropy deficit smaller than this advantage. The resulting difference is positive even at the filter maximizing the Bell violation relative to the rare-outcome probability.

Random postselection can improve key rates~\cite{xu}, but a later flag can reveal an earlier secret bit~\cite{SW}. We disclose flags and test records only in a random sample drawn after the last measurement. A dimension-independent smooth min-entropy bound accounts for this leakage even in devices with memory.

\section{Security criterion and main result}\label{sec:model}
\subsection{Sequential use of two uncharacterized devices}
Alice and Bob work in separate laboratories with trusted classical controllers, private randomness and an authenticated public channel~\cite{arv,AFRV,zhang}. The untrusted source, the devices and Eve may share any initial state, including all incoming systems. Each device can retain its entire local history and perform arbitrary sequential instruments. The controllers draw fresh, mutually independent coins, jointly independent of the prior state of both laboratories and Eve, including all hidden histories. Each device receives only its current local question from its controller. In particular, Alice's binary input conceals whether the round is for generation or testing. Both controllers record their answers before either draws the next question. A fixed schedule with answer deadlines enforces this order.

During data acquisition the laboratories are isolated from one another and from outside systems. Alice's controller applies the same deadline, validation rule and fallback outcome in both binary modes. Both controllers defer all public discussion until after the last call, with fixed timing and padding. The devices receive no feedback. Their memories remain isolated, including against leakage through later reuse~\cite{memory}. We work in the tensor-product model with normal states.

For the honest implementation, each call uses an independent copy of the specified state. The rate counts every input pair, including tests and discarded positions. Let $F_{\rm acc}$ be final acceptance, let $T$ be the full public transcript including all public seeds and decisions, and let $K_A,K_B$ be the two final keys of length $\ell=\lfloor nr\rfloor$. A subscript $\land F_{\rm acc}$ denotes a subnormalized branch. Define
\[
 \tau^{\rm eq}_\ell=2^{-\ell}\sum_{a\in\{0,1\}^\ell}|aa\rangle\langle aa|.
\]
We call $r$ achievable if the following two conditions hold. We require honest acceptance with probability tending to one and, uniformly over adversarial implementations,
\begin{equation}\label{eq:security}
 \eps_{\rm tot}(n)=
 \tfrac12\left\|\rho_{K_A K_B E T\land F_{\rm acc}}
 -\tau^{\rm eq}_{\ell}\otimes\rho_{E T\land F_{\rm acc}}\right\|_1\longrightarrow0 .
\end{equation}
This compares both accepted keys with a common, uniform string independent of Eve and the transcript, weighted by the actual probability of acceptance~\cite{portmann}. The ideal branch uses the actual marginal on $ET$. For an honest behavior $p_\star(a,b\mid x,y)$, let $\Kseq(p_\star)$ denote the supremum of the achievable rates in this model. Throughout, $p_\star$ denotes the full behavior. The scalar $p$ introduced in Section~\ref{sec:source} is one of its marginals in the honest realization.

\begin{theorem}[Device-independent key from a PPT state]\label{thm:main}
There is a behavior $p_\star$ with a rank-four, entangled two-qutrit realization satisfying $\rho^{T_B}=\rho$ for which
\[
 \Kseq(p_\star)\ \ge\ 6\cdot10^{-85}\quad\text{bits per input pair}.
\]
A sequential protocol achieves $r=6\cdot10^{-85}$.
Alice has two questions with two and three outcomes, respectively. Bob has three binary questions. One pair of devices may be used for the whole experiment. For all sufficiently large $n$, the protocol satisfies $\eps_{\rm tot}(n)\le 3n^{-2}+n^{-3}$ against arbitrary sequential quantum implementations in the model above.
\end{theorem}

The theorem uses a single finite example. Sections~\ref{sec:source}--\ref{sec:witness} give the honest state and certify the one-round advantage. Sections~\ref{sec:records}--\ref{sec:security} specify the protocol and prove Theorem~\ref{thm:main}. Appendix~\ref{sec:protocol-steps} lists the steps through error verification. Sections~\ref{sec:moroder} and~\ref{sec:limits} treat the one-sided example and the asymptotic optimization, respectively.

\subsection{Scope of the revised Peres conjecture}\label{sec:scope}
Arnon-Friedman and Leditzky (AFL) formulate Conjecture~11 as follows~\cite[Sec.~III.A]{af}.
\begin{quote}
\itshape Bound entangled states cannot be used to produce a key by any DIQKD protocol.
\end{quote}
We use the arXiv numbering of Ref.~\cite{af}. On the operational reading, one DIQKD protocol with a bound entangled honest source suffices to refute the conjecture. Theorem~\ref{thm:main} supplies one and answers the PPT question in Ref.~\cite{zoo} under criterion~\eqref{eq:security}. The honest source supplies~\eqref{eq:source} directly. Only the one-sided protocol in Section~\ref{sec:moroder} requires trusted filtering.

In every generation round Alice asks her binary question and Bob privately chooses one of three tested questions. No shared secret string coordinates these choices. On sampled generation rounds the parties exchange outcome-dependent pass flags. Bob then reconciles his bits to Alice. Section~\ref{sec:vb-extra} explains why the calculation in Eq.~(45) of Ref.~\cite{af} leaves this processing open.

\paragraph{How the capacity definition enters.}
AFL describe predetermined generation inputs in Sec.~II.A. Immediately after Eq.~(21c) they emphasize the role of a special input pair in their framework and leave open whether the capacity of Kaur, Wilde and Winter~\cite{kww} is more general. Their first evidence for the conjecture in Sec.~III.B concerns protocols of the form of their Protocol~1. After Eq.~(14) and again in Sec.~IV, AFL also discuss extensions to several generation inputs. In their example, the random-basis protocol of Schwonnek et al.~\cite[Box~1, step~2]{schwonnek}, both parties announce their inputs. Keeping Bob's setting private changes the information available to Eve, as shown in Section~\ref{sec:private-bit}.

\paragraph{Two unresolved capacity questions.}
Let $\Sigma(p_\star^{\times n})$ denote the quantum realizations of the exact product behavior
\[
 p_\star^{\times n}(a^n,b^n\mid x^n,y^n)
   =\prod_{i=1}^n p_\star(a_i,b_i\mid x_i,y_i)
\]
for every pair of input words. As in AFL's Eqs.~(2)--(3), a realization $\sigma$ specifies a state with an external reference and local measurements indexed by the input words. Write $\sigma^{x^n,y^n}_{A^nB^nE}$ for the state of the classical answers and quantum reference after these measurements. The product constraint fixes the law of the answers. It imposes no explicit requirement that a device return its first answer before receiving the second question.
\begin{enumerate}
\item \emph{One fixed input pair.}
Write $\Kafl(p_\star,\hat x,\hat y)$ for the capacity in AFL Definition~3. The source for local operations and public communication is $\sigma^{\hat x^n,\hat y^n}_{A^nB^nE}$ for the constant words $\hat x^n=(\hat x,\ldots,\hat x)$ and $\hat y^n=(\hat y,\ldots,\hat y)$. Two-way discussion is allowed. Local randomness used after measurement cannot select which physical question produced an output. Is $\Kafl(p_\star,\hat x,\hat y)$ positive for some pair?
\item \emph{Private inputs with joint block measurements.}
Consider the following extension. Alice repeats her binary question $x_{\rm bin}$ and Bob privately draws a uniform word $j^n\in\{0,1,2\}^n$. Bob keeps the word in a local classical register $D_B$. The source for distillation is now
\[
 \frac{1}{3^n}\sum_{j^n\in\{0,1,2\}^n}
 |j^n\rangle\langle j^n|_{D_B}\otimes
 \sigma^{x_{\rm bin}^n,j^n}_{A^nB^nE}.
\]
This source supplies only generation data, without interleaved tests. Can one distill key at positive rate from these data uniformly over $\Sigma(p_\star^{\times n})$ if each device may perform a joint measurement on receiving its entire word?
\end{enumerate}
Both questions use AFL's security requirement in Eqs.~(5)--(6). At each $n$ one distillation map must produce a uniform agreed key independent of the reference and public discussion, up to a trace-norm error vanishing uniformly in $\sigma$. The rate is the limit superior of the output length divided by $n$.

Theorem~\ref{thm:main} leaves both questions open. In the actual protocol the parties interleave tests with generation rounds, reveal only selected records and enforce the order of the calls. Section~\ref{sec:causal} explains where that order enters the proof. Section~\ref{sec:abort-comparison} compares the security criteria on the causal realizations of $p_\star^{\times n}$.

\paragraph{Conventions.}
Write $h_2(t)=-t\log_2t-(1-t)\log_2(1-t)$ with $0\log 0=0$.
Entropies are in bits except where nats are indicated. We use $D_+$ for the positive part of a Hermitian operator $D$. Weighted entropies of subnormalized classical branches mean the probability of the branch times the entropy of its normalized state, with value zero at weight zero. We use these weights for one-round von Neumann entropies and apply the smooth min-entropy bounds to normalized states.

In finite dimension we use $H(A|B)_\omega=S(\omega_{AB})-S(\omega_B)$ with $S(\omega)=-\tr\omega\log\omega$. For positive operators of trace at most one, define~\cite{Tom}
\[
 H_{\min}(A|B)_\omega=-\log\inf\{t\ge0:\ \omega_{AB}\preceq t I_A\otimes\gamma_B,\ \gamma_B\succeq0,\ \tr\gamma_B=1\}.
\]
For normalized $\omega$, $H^\eps_{\min}$ is the supremum of $H_{\min}$ over subnormalized $\widetilde\omega$ within purified distance $\eps$, where $P(\omega,\widetilde\omega)=\sqrt{1-\|\sqrt{\omega}\sqrt{\widetilde\omega}\|_1^2}$. The logarithm has base two for bits and base $e$ for nats.

\clearpage
\endgroup
\section{A two-qutrit source and its Bell test}\label{sec:source}
\subsection{The honest state}
For a vector $w$ let $P_w=|w\rangle\langle w|$ without normalization.
Write $e=|0\rangle$, $P=P_e$ and $Q=I-P$ on a qutrit. Fix an integer
$k\ge2$ and $0<v\le1/2$. In tensor order Alice, Bob, put
\begin{align*}
 w_1&=(|12\rangle+|21\rangle)/\sqrt2,\qquad
 w_2=(|00\rangle+|11\rangle-|22\rangle)/\sqrt3,\\
 w_3&=\sqrt2\,|01\rangle+(k+1)|10\rangle/\sqrt2+k(|11\rangle+|22\rangle),\\
 w_4&=\sqrt2\,|02\rangle-(k+1)|20\rangle/\sqrt2+k(|21\rangle-|12\rangle),\\
 L_k&=[4k^2-2(k+1)]P_{w_1}+3(k+1)P_{w_2}+P_{w_3}+P_{w_4}.
\end{align*}
The parameter $k$ changes the matrix entries while the local dimension stays three. We apply a local filter to the family of Moroder et al.~\cite{mor},
\begin{equation}\label{eq:source}
 \sigma_{k,v}=\frac{(I\otimes K_v)L_k(I\otimes K_v)}{N},\qquad
 K_v=\sqrt{2v}\,P+Q,\quad F=2v(k+1),\quad N=8k^2+4+F(k+2).
\end{equation}
In Theorem~\ref{thm:main} the honest source supplies $\sigma_{k,v}$ directly. The theorem requires no trusted filtering or heralding. Section~\ref{sec:moroder} gives a separate one-sided protocol starting from the unfiltered state.

\begin{proposition}\label{prop:ppt}
The state in~\eqref{eq:source} has rank four and is invariant under partial transposition on Bob.
\end{proposition}
\begin{proof}
The four nonzero vectors are mutually orthogonal and all coefficients are positive. The filter is invertible. To check partial transposition, put $E_{ij}=|i\rangle\langle j|$ and $S_{ij}=E_{ij}+E_{ji}$ on Bob. For $ij=01,02,12$ the blocks $\langle i|_A L_k |j\rangle_A$ are respectively
\[
 \begin{aligned}
 &(k+1)S_{01}+\sqrt2 k(E_{11}-E_{22}),\\
 &-(k+1)S_{02}+\sqrt2 kS_{12},\\
 &k(k+1)S_{02}/\sqrt2+(k^2-k-1)S_{12}.
 \end{aligned}
\]
They are real symmetric, as are the diagonal blocks. This property survives congruence by $K_v$. The trace after filtering is
$4+8k^2+2v(k+1)(k+2)=N$.
\end{proof}

\subsection{Questions, outcomes and forbidden coincidences}
Let $\phi_i=2\pi i/3$, $a_i=\cos\phi_i$ and $b_i=\sin\phi_i$ for $i=0,1,2$.
Alice has a binary question with effect $P$ for the outcome $A=1$ and a second question with trit outcome $i$ in the basis
\[
 f_i=(1,\sqrt2\, a_i,\sqrt2\, b_i)^\top/\sqrt3 .
\]
Define the real unit vectors
\[
 \mathbf t_i=(0,a_i,-b_i)^\top,\qquad
 \mathbf l_i=(0,b_i,a_i)^\top,\qquad
 r_i=(e-\sqrt v\,\mathbf t_i)/\sqrt{1+v}.
\]
Bob has three binary questions. On input $j$ he reports a click $C=1$ for the effect $P_{r_j}$. On contracting Alice's measurements with $N\sigma_{k,v}$ we obtain the following unnormalized operators on Bob.
\begin{equation}\label{eq:assemblage}
 \begin{aligned}
 R_1&=2Q+FP,\qquad R_0=4k^2 Q+F(k+1)P,\\
 T_i&=\frac{F(k+2)}{3}\,P_{e+\mathbf t_i/\sqrt v}
                      +2k(k-1)P_{\mathbf l_i}.
 \end{aligned}
\end{equation}
For instance, on the outcome $i=0$ the projections of $w_2,w_3$ after filtering are parallel to $e+\mathbf t_0/\sqrt v$. Those of $w_1,w_4$ are parallel to $\mathbf l_0$. The remaining contractions use $\cos(2\phi_i)=a_i$ and $\sin(2\phi_i)=-b_i$. We have $\sum_i T_i=R_1+R_0$ and $T_i r_i=0$. Thus a matched trit and click never occur in the ideal experiment.

For any realization let $p=\Pr(A=1)$, $q=\Pr(C=1)$, $x=\Pr(A=1,C=0)$ and $y=\Pr(A=1,C=1)$ for the binary question and uniform $j$. Thus $p=x+y$. Let
$z=\sum_{j=0}^2\Pr(i=j,C=1\mid\text{trit},j)$, a sum of three conditional probabilities. In the honest realization
\begin{equation}\label{eq:data}
 \begin{aligned}
 p&=(4+F)/N,\qquad y=\frac{F+2v}{(1+v)N},\qquad x=p-y,\\
 q&=y+\frac{4vk^2+F(k+1)}{(1+v)N},\qquad z=0 .
 \end{aligned}
\end{equation}

\subsection{Bell violation relative to a rare event}
Consider the Bell functional
\begin{equation}\label{eq:bell}
 \mathcal I=3y-z-2p=p-3x-z .
\end{equation}
For a local deterministic assignment with $A=1$, the assigned trit cancels the contribution of the corresponding click. At most two clicks contribute. For $A=0$ the expression is $-z$. The local bound is therefore zero. Every nonsignalling table satisfies $\mathcal I\le p$.

For the honest source,
\[
 \frac{\mathcal I}{p}=\frac{3v(k+2)}{(1+v)[2+v(k+1)]}-2.
\]
The derivative has the sign of $2-(k+1)v^2$. For $k\ge7$ the maximum over the filter parameter is at $v=\sqrt{2/(k+1)}$. If $h=k^{-1/2}$ and $v\sim ch$ for fixed $c>0$, then
\begin{equation}\label{eq:scale}
 \begin{aligned}
 \mathcal I/p &=1-3(c+2/c)h+o(h),\\
 p&\sim(c/4)h^3,\quad q\sim(3c/4)h,\quad
 x\sim(c/4)(c+2/c)h^4 .
 \end{aligned}
\end{equation}
The relative violation approaches one while the absolute violation tends to zero. The normalization is by the observed marginal $p$. We make no claim of proximity to a quantum optimum of the unnormalized functional. At each sufficiently large finite $k$ the violation certifies that $\sigma_{k,v}$ is entangled. All parameter estimation below uses linear frequency scores, so no division by an empirical rare-event probability is required.

\section{Choosing the raw key}\label{sec:bit}

\subsection{Why an extra key measurement falls short in the V\'ertesi--Brunner example}\label{sec:vb-extra}

For the Bell pair of Section~\ref{sec:intro}, Bob adds a measurement $B_2$
to predict Alice's outcome on $A_0$. Could the same idea turn the certified
randomness of the V\'ertesi--Brunner experiment~\cite{vb} into a secret key?
Arnon-Friedman and Leditzky~\cite{af} considered this question in both
directions of reconciliation. We first reproduce their calculation and
specify what it rules out. Throughout this subsection, equation numbers
attributed to Ref.~\cite{af} refer to arXiv:2005.12325.

\paragraph{Giving the receiver the entire qutrit.}
Use the original state and measurements in Eqs.~(33)--(42) of
Ref.~\cite{af}, with Eve holding a purification. In this subsection $x,y$
are the input labels of that paper. Alice has three binary measurements.
Bob has a ternary measurement at $y=0$ and a binary one at $y=1$.
Fix any one of these five measurements on the sending side and let $X$
be its unprocessed outcome. Write $Q$ for the receiving party's quantum
system before measurement and $Y$ for the result of an arbitrary additional
measurement on $Q$. Data processing gives $I(X;Y)\le I(X;Q)$. The
receiver's local measurement leaves the marginal on $XE$ unchanged, so
the raw Devetak--Winter expression~\cite{dw} obeys
\[
 H(X|E)-H(X|Y)\ \le\ H(X|E)-H(X|Q).
\]
The right-hand side is independent of the additional measurement.

\begin{table}[htbp]
\centering\small
\caption{Original V\'ertesi--Brunner realization with a purifying reference.
The last column is the difference of the two conditional entropies before
rounding, in bits per use of the indicated setting. The unrounded difference bounds the raw
expression for every receiver measurement. Entries are rounded to the nearest $10^{-6}$ bit.}\label{tab:vb-raw}
\renewcommand{\arraystretch}{1.1}
\begin{tabular}{@{}llcrrr@{}}
\toprule
Sender & Setting & Outcomes & $H(X|E)$ & $H(X|Q)$ & Difference\\
\midrule
Alice & $x=0$ & 2 & $0.303444$ & $0.392521$ & $-0.089078$\\
Alice & $x=1$ & 2 & $0.303444$ & $0.392521$ & $-0.089078$\\
Alice & $x=2$ & 2 & $0.303444$ & $0.392521$ & $-0.089078$\\
Bob   & $y=0$ & 3 & $0.910571$ & $1.233732$ & $-0.323160$\\
Bob   & $y=1$ & 2 & $0.005527$ & $0.010722$ & $-0.005195$\\
\bottomrule
\end{tabular}
\end{table}

To compute Table~\ref{tab:vb-raw}, purify the spectral decomposition as
$|\Psi\rangle=\sum_{i=1}^4\sqrt{\lambda_i}\,|\psi_i\rangle|i\rangle_E$,
where $(\lambda_1,\ldots,\lambda_4)=(3257,1800,1800,27)/6884$.
For each sender effect $M_u$, trace out the sender after applying
$\sqrt{M_u}$ to $|\Psi\rangle$. Denote the two marginal blocks of the
resulting subnormalized state on $QE$ by $\omega_Q^u$ and $\omega_E^u$.
For $R=Q,E$ we evaluate
\[
 H(X|R)=\sum_u S(\omega_R^u)-S\!\left(\sum_u\omega_R^u\right),
 \qquad S(D)=-\tr D\log_2 D .
\]
The first term is the entropy of the block diagonal state on $XR$.
For the ternary measurement each effect has rank one, so each nonzero
conditional state on $QE$ is pure after normalization. The first terms
then cancel in the difference, giving the independent check $S(Q)-S(E)$.
The ancillary program described in Appendix~\ref{sec:verification} verifies all five rows.

\paragraph{A small error rate from a constant guess.}
For Bob's binary setting $y=1$ the effect for $X=0$ is
$|2\rangle\langle 2|$. In the spectral order of Ref.~\cite{af}, the
blocks on Alice's qutrit and on Eve's system are
\[
\begin{aligned}
 6884\,\omega_Q^0&=\operatorname{diag}(1/2,1/2,9),&
 6884\,\omega_Q^1&=\operatorname{diag}(3275,3275,324),\\
 6884\,\omega_E^0&=\operatorname{diag}(0,1/2,1/2,9),&
 6884\,\omega_E^1&=\operatorname{diag}(3257,3599/2,3599/2,18).
\end{aligned}
\]
Indeed, projecting Bob onto $|2\rangle$ annihilates the first
eigenvector. The three remaining vectors on Alice's side are mutually
orthogonal, with squared norms $1/2,1/2,9$ after including the spectral
weights and scaling by $6884$. This gives both zero-outcome blocks.
Subtracting them from the corresponding marginals gives the other two.

Let $0\preceq F\preceq I$ be the effect of Alice guessing zero. Any
measurement followed by a binary decision gives such an effect. The
quantum bit error rate (QBER) is
\[
 \Pr(\widehat X\ne X)
 =\tr[(I-F)\omega_Q^0]+\tr[F\omega_Q^1]
 =\frac{10}{6884}+\tr[F(\omega_Q^1-\omega_Q^0)] .
\]
Since $6884(\omega_Q^1-\omega_Q^0)=
\operatorname{diag}(6549/2,6549/2,315)\succ0$, equality with $10/6884$
holds precisely for $F=0$. Alice always guesses one and achieves a QBER
of only $0.14526438\ldots\%$. The decision effect is unique, although
many measurements can lead to this decision. The constant guess carries
zero information about $X$.

For reconciliation Alice can retain the full outcome $Y$ of a measurement
in the common eigenbasis of the two $Q$ blocks. This gives
$H(X|Y)=H(X|Q)$ and hence
$I(X;Y)=h_2(10/6884)-H(X|Q)=0.005066116349\ldots$ bits, even though
the optimal binary guess is still one for every $Y$.
Both conditional entropies can be read off from the diagonal blocks.
Each coordinate contributes its total mass times the binary entropy
of its posterior probability of zero. Thus
\[
 \begin{aligned}
 6884\,H(X|Q)&=6551h_2(1/6551)+333h_2(1/37),\\
 6884\,H(X|E)&=3600h_2(1/3600)+27h_2(1/3).
 \end{aligned}
\]
This gives an analytic sign check for the smallest absolute difference
in Table~\ref{tab:vb-raw}. The function $f(t)=t h_2(1/t)$ is strictly
increasing for $t>1$ because $f'(t)=\log_2(t/(t-1))>0$.
Consequently $f(6551)>f(3600)$. Also
$333h_2(1/37)>9\log_2 37>45$, whereas $27h_2(1/3)\le27$.
It follows without numerical diagonalization that
\[
 H(X|E)-H(X|Q)<-18/6884<0 .
\]

\paragraph{Scope of Eq.~(45) in Ref.~\cite{af}.}
The five negative signs in Table~\ref{tab:vb-raw} reproduce the finding
of Arnon-Friedman and Leditzky. For the stated realization, changing the receiver's
measurement alone cannot make the unprocessed, single-round difference
positive. For a fixed classical--quantum--quantum source, the achievable
rate $\max\{0,H(X|E)-H(X|Q)\}$ gives only the trivial lower bound of
zero in all five cases. For independent copies of
such a source, Theorem~6 of the arXiv version of Ref.~\cite{dw} gives
\[
 K_{\to}(\omega_{XQE})=
 \lim_{n\to\infty}\frac1n
 \max_{X^n\to U\to T}
 \bigl[I(U;Q^n|T)-I(U;E^n|T)\bigr].
\]
The maximization allows stochastic processing of the sender's word to
$U$ and public information $T$ derived from $U$. The raw calculation
takes $n=1$, $U=X$ and $T$ constant. It leaves open what can be gained
by preprocessing or by interactive public discussion.

\paragraph{What a tighter entropy bound can certify.}
Brown, Fawzi and Fawzi~\cite{bff} developed semidefinite relaxations
that directly lower bound the conditional von Neumann entropy in a
device-independent experiment. Their method also accommodates noisy
preprocessing~\cite[Eq.~(28)]{bff}. To see the limitation for the raw
variable above, fix a receiver measurement and let $p$ be the data
produced by the original realization with that measurement. For any
valid Brown--Fawzi--Fawzi lower bound $L_{\rm BFF}(p)$ on the raw
entropy,
\[
 L_{\rm BFF}(p)
 \le \inf_{\mathcal R\,:\,\mathcal R\ {\rm realizes}\ p}
          H_{\mathcal R}(X|E)
 \le H_{\rm VB}(X|E).
\]
The last inequality holds because the original realization is feasible.
Subtracting the observed $H_p(X|Y)$ therefore gives at most the
unrounded difference underlying the corresponding row of Table~\ref{tab:vb-raw}, even if the
infimum is evaluated exactly. For the processed variable introduced
below, Section~\ref{sec:single} derives an analytic lower bound on the
conditional von Neumann entropy using five discrimination thresholds.

\paragraph{Fixed input pairs.}
BrightBurrow Labs~\cite[Theorem~3, items~3--4]{brightburrow} report a zero
two-way DI key rate for each of the six fixed input pairs of the original
V\'ertesi--Brunner experiment, even with full statistics. Their one-way
zero-key criterion based on the Bell score and a fixed binary table
requires $p_{00}\ge(6/5)I_{\rm VB}$. To compare with Section~\ref{sec:source},
exchange the parties, label the click and the rare outcome by zero and
match the trit labels. Then $I_{\rm VB}=\mathcal I$. At the parameters in~\eqref{eq:params},
symmetry and $z=0$ give, for each binary pair,
\[
 \frac{p_{00}}{I_{\rm VB}}
 =\frac{\mathcal I+2\Pr(A=1)}{3\mathcal I}
 =\frac{8\,888\,888\,889}{8\,888\,711\,111}
 =1.000020000425\ldots < \frac65 .
\]
Thus this criterion does not apply to our example.

\subsection{A private input and a noisy key bit}\label{sec:private-bit}
\paragraph{A precedent in the CHSH protocol.}
Ac\'in, Gisin and Masanes~\cite{agm06} proposed using all four CHSH
input pairs for key generation. Bob announces his setting and Alice
uses her private setting to correct the sign of the anticorrelation.
Scarani et al.~\cite[Sec.~III.C]{scarani06} describe the same
procedure with the roles exchanged. In their \emph{pseudo-sifting}
step Alice announces her input $s\in\{0,1\}$, Bob keeps his input
$t\in\{0,1\}$ private and replaces his bit $b$ by $b\oplus st$.
All four input pairs contribute to the raw key. Both papers analyze
individual attacks under a no-signaling assumption. The connection
here concerns the use of a private measurement setting. Our security
proof treats sequential quantum devices with memory.

\paragraph{Bob's private choice among three settings.}
We return to the state and party labels of Section~\ref{sec:source}.
As in the pseudo-sifting step of Scarani et al., Bob does not announce
his generation input. In our protocol Alice always asks the binary
question in generation rounds. Bob independently draws $j$ uniformly
from $\{0,1,2\}$ and applies the same processing rule to his outcome
for all three settings. The controllers use independent private coins
and fix the parameters $0<\alpha,\beta\le1$ in advance.
\begin{samepage}
\begin{enumerate}
\item In generation Alice sets $J=1$ on $A=1$ and with probability $\beta$ on $A=0$. Otherwise $J=0$.
\item In every slot Bob sets $K=1$ on $C=0$ and with probability $\alpha$ on $C=1$. Otherwise $K=0$.
\item Without knowing Alice's mode or $J$, Bob sets $U=1$ on a click and draws a fresh fair bit on a no-click. For the analysis of a generation slot, define $\wt=U$ if $J=K=1$ and $\wt=\perp$ otherwise.
\end{enumerate}
\end{samepage}
\paragraph{What the reference learns.}
Both flags will be public on sampled generation trials. Bob announces $j$ on sampled tests only. His device receives the input and can retain it in its isolated memory. Write $\omega^{(j)}_{u,f}$ for Eve's subnormalized state for $\wt=u$ and flags $f=(J,K)$ conditional on input $j$ in a generation trial. Her one-round block in the protocol and the block she would receive if Bob also announced $j$ are, respectively,
\[
 \omega_{u,f}=\frac13\sum_{j=0}^2\omega^{(j)}_{u,f},
 \qquad
 \omega^{\rm pub}_{u,f}=\frac13\sum_{j=0}^2
 |j\rangle\langle j|\otimes\omega^{(j)}_{u,f}.
\]
The factor $1/3$ is the prior probability of the setting. The blocks already include the probabilities of the bit and flags. For example, with $w_j(f)=\sum_u\tr\omega^{(j)}_{u,f}$, the posterior probability of $j$ given a flag pair $f$ of positive probability is $w_j(f)/\sum_i w_i(f)$. It need not be uniform. The first expression accounts for this reweighting. The effect of subsequent disclosures on earlier symbols requires the separate argument of Section~\ref{sec:sampling}.

\paragraph{Can one replace the private choice by a fourth question?}
In the honest realization the trine vectors satisfy $\sum_j\mathbf t_j=0$ and $\sum_j P_{\mathbf t_j}=3Q/2$. Expanding the projectors gives the averaged click effect
\[
 \overline C=\frac13\sum_{j=0}^2P_{r_j}=\frac{P+(v/2)Q}{1+v}.
\]
Even the complete joint probability table for a fourth question with this intended effect fails to certify that its effect equals the average of the other three.

To see this, append a fair classical sign $S\in\{-1,1\}$, independent of the source, with copies held by Bob's device and the external reference. Keep all original measurements unchanged. For the fourth question use the click effect
\[
 C_{\rm new}^{(s)}=\overline C+s\kappa I\quad\text{when }S=s,
 \qquad 0<\kappa<\frac{v}{2(1+v)}.
\]
For $0<v\le1/2$ the smallest eigenvalues of $\overline C$ and $I-\overline C$ are $v/[2(1+v)]$ and $v/(1+v)$, respectively. Both choices are therefore valid effects. Their average is $\overline C$, so linearity reproduces every joint probability with every Alice measurement. On each occupied sector, however, the fourth effect differs from the average of the original three. In particular,
\[
 \Pr(C=1,S=s\mid\text{fourth question})=\frac{q+s\kappa}{2},
 \qquad
 \Pr(C=1,S=s\mid\text{private choice})=\frac q2 .
\]
Thus the statistics on Alice and Bob's side can agree while the reference blocks differ. This rules out identifying the operators from these data alone. It leaves open whether weaker constraints could suffice to certify key for the fourth question. Appendix~\ref{sec:axis} treats a different extra question with effect $P$.

\paragraph{The cost of agreement.}
Suppose $\wt$ and Alice's outcome $A$ were conditionally independent given the flags. Then
\[
 H(\wt\mid A,J,K)=H(\wt\mid J,K)\ge H(\wt\mid E,J,K).
\]
The equality follows from conditional independence and the inequality from strong subadditivity. Bob's fresh coins alone therefore cannot give the positive entropy difference we need. The relevant gain comes from Alice's ability to predict his processed bit.

Let $Y_0=\beta q+(1-\beta)y$ and $W=\beta+(1-\beta)p-(1-\alpha)Y_0$. These are the probabilities of an Alice pass with a click, and of a double pass, respectively. Bob reconciles to Alice. With $\ec=H(\wt|A,J,K)$ the ideal coding cost, define
\begin{equation}\label{eq:gain}
 W-\ec\ \ge\ \gain=(x+\alpha y)
 \left[1-h_2\left(\frac{x/2+\alpha y}{x+\alpha y}\right)\right].
\end{equation}
To evaluate $\ec$ exactly, let $w_{au}$ be the joint probability of $A=a$,
a double pass and $U=u$ in a generation slot. The coin rules give
\[
\begin{aligned}
(w_{10},w_{11})&=(x/2,x/2+\alpha y),\\
(w_{00},w_{01})&=\beta\big((1-p-q+y)/2,(1-p-q+y)/2+\alpha(q-y)\big).
\end{aligned}
\]
With $w_{a\bullet}=w_{a0}+w_{a1}$ we have
\[
 W=w_{0\bullet}+w_{1\bullet},\qquad
 \ec=\sum_{a:\,w_{a\bullet}>0} w_{a\bullet} h_2(w_{a0}/w_{a\bullet}).
\]
Indeed the other flag pairs fix $\wt=\perp$. Each branch contributes a
nonnegative gain $w_{a\bullet}[1-h_2(w_{a0}/w_{a\bullet})]$, taken as zero at zero weight.
Keeping just the $A=1$ branch gives~\eqref{eq:gain}.

The no-click coin makes $\wt$ nearly fair on the dominant branch. Alice's rare outcome shifts the odds towards a click. Our task is to bound Eve's departure from a fair bit on the entire retained ensemble. In particular we need this departure weighted by the pass probability, since error correction is paid on the same scale.

\section{From Bell probabilities to conditional entropy}\label{sec:single}
\subsection{A bound after any event on the reference}
We prove the entropy estimates in arbitrary finite dimension. Section~\ref{subsec:normal-states} extends the final security guarantee to normal states. We impose no further restrictions on the devices or their joint state with the external quantum reference $E$. A binary effect $0\preceq M\preceq I$ on $E$ selects a branch of mass $t$. Subscripts $M$ denote joint probabilities with this event, without renormalization. The quantities $x$ and $z$ below refer to the original experiment. Set
\[
 D=3x,\qquad L=(1+\theta)D+(1+1/\theta)z,\qquad \theta>0 .
\]
\begin{lemma}\label{lem:branch}
For every reference effect,
\begin{equation}\label{eq:event}
 p_M^2\le(2t+p_M)L/3,\qquad q_M\le(2t+z)/3 .
\end{equation}
\end{lemma}
\begin{proof}
Purify the filtered branch to a vector $\psi$ of squared norm $t$. A simultaneous local projective dilation is available by adjoining initialized ancillas for the finite collection of questions. Write $A$ for the rare projector, $D_i$ for Alice's trit projectors and $C_i$ for Bob's click projectors. Operators on opposite sides commute. Using only projectivity, completeness and this commutation gives
\[
 p_M=\sum_i\langle A\psi,D_i\psi\rangle
 =\sum_i\langle (I-C_i)A\psi,A D_i\psi\rangle
  +\sum_i\langle D_i A\psi,C_i D_i\psi\rangle .
\]
Indeed $D_i C_iD_i=C_iD_i$. This identity does not require $A$ and $D_i$ to commute. Cauchy--Schwarz yields
\[
 p_M\le\sqrt{D_M\sum_i\|A D_i\psi\|^2}+\sqrt{p_M z_M}.
\]
Since $\sum_i(I-A)D_i\psi=(I-A)\psi$, we have
$\sum_i\|(I-A)D_i\psi\|^2\ge(t-p_M)/3$. Thus the first sum of squared norms is at most $(2t+p_M)/3$. Use $p_M\le(2t+p_M)/3$, $D_M\le D$ and $z_M\le z$, and square using Young's inequality. For the other assertion, on Bob's question $i$ bound the click weight by $t-\|D_i\psi\|^2+\|C_iD_i\psi\|^2$. Summing over the three questions gives $3q_M\le2t+z_M\le 2t+z$.
\end{proof}

The same reference effect $M$ selects the branch for all three terms. This is what gives $\sum_i\|D_i\psi\|^2=t$ in the last step. With a public setting register the reference could use $\sum_i|i\rangle\langle i|\otimes M_i$. The three terms would then involve different filtered vectors, and completeness of the trit measurement would no longer give the common-branch identity. This is where the first of the two ensembles in Section~\ref{sec:private-bit} enters the discrimination bound.

Let $X,Y$ be the subnormalized states of $E$ for no-click and click after Alice passes and before Bob thins, with $j$ averaged out. Thus $\tr Y=Y_0$. For $u>2$ and $r=u-2$ we claim
\begin{equation}\label{eq:disc}
 d(u)=\tr(Y-uX)_+\le B(u)=
 \frac{L(1-\beta+\beta r/6)^2}{2\beta r}+
 \frac{\beta(1+u)z}{3}.
\end{equation}
Indeed, $\tr MY\le\beta q_M+(1-\beta)p_M$ and $\tr MX\ge\beta(t-q_M)$. By~\eqref{eq:event},
\[
 \tr M(Y-uX)\le (1-\beta)p_M-\beta rt/3+\beta(1+u)z/3.
\]
For $L>0$ substitute $t\ge(3p_M^2/L-p_M)/2$ to obtain
\[
 \tr M(Y-uX)\le
 (1-\beta+\beta r/6)p_M-\frac{\beta r}{2L}p_M^2+
 \frac{\beta(1+u)z}{3}.
\]
The unconstrained maximum over $p_M$ is $B(u)$. Taking the supremum over effects gives~\eqref{eq:disc}. If $L=0$, use $p_M=0$ directly. Set $B(0)=Y_0=d(0)$. Each $B(u)$ used here is linear in $(x,y,q,z)$.

\subsection{An entropy bound for arbitrary binary ensembles}
For $0\preceq B\preceq\xi$, consider a classical bit with reference blocks $\xi-B,B$. Let $H_{\rm wt}$ be its weighted conditional von Neumann entropy in bits and $d_B(t)=\tr(B-t\xi)_+$. The integral formula for relative entropy~\cite{fr,ks2} gives
\begin{equation}\label{eq:integral}
 (\ln2)H_{\rm wt}=\int_0^1\frac{(1-t)\tr B-d_B(t)}{t(1-t)}\,dt .
\end{equation}
To verify this, use $D_{\rm rel}(A\|C)=\tr A(\ln A-\ln C)$. For $0\preceq A\preceq C$, Theorem~6 of Ref.~\cite{fr}, with the change of variables $u=-t/(1-t)$ on its negative half-line, gives
\[
 D_{\rm rel}(A\|C)=\tr(A-C)+\int_0^1\tr(uC-A)_+\,du/u .
\]
Apply this to $-D_{\rm rel}(B\|\xi)-D_{\rm rel}(\xi-B\|\xi)$. Use $\tr(t\xi-B)_+=d_B(t)+t\tr\xi-\tr B$ and change $t$ to $1-t$ in the second integral. This proves~\eqref{eq:integral}, with the zero block interpreted by continuity.

Choose $0=u_0<u_1<\cdots<u_4$, $u_1>2$, and define five discrimination thresholds and a right endpoint.
\begin{equation}\label{eq:knots}
 t_i=\frac{1/2+\alpha u_i}{1+\alpha u_i}\quad(0\le i\le4),\qquad t_5=1 .
\end{equation}
Write $m_{-1}=0$, $m_i=[h_2(t_{i+1})-h_2(t_i)]/(t_{i+1}-t_i)$ for $0\le i\le4$, and $c_i=m_{i-1}-m_i>0$. Put $c'_0=2-m_0$ and $c'_i=c_i$ for $1\le i\le4$.

We need a bound stable under summation and conditioning. For a family of positive blocks $T=(T_{yz})$, the indices denote a public label $y$ and a private bit $z$. Fix a distinguished label $y_*$ and put $\xi=T_{y_*0}+T_{y_*1}$, $B=T_{y_*1}$. These are local definitions, independent of the earlier notation for Bell probabilities. Define the full chord expression in nats by
\begin{equation}\label{eq:chord}
 \cH(T)=(\ln 2)\left[2\tr B-\sum_{i=0}^4 c'_i\,\tr(B-t_i\xi)_+\right].
\end{equation}
It lower bounds the weighted entropy of the bit given the public label and reference, in nats. To see this, upper bound the convex function $d_B$ by its chords at $0,t_0,\dots,t_5$. In particular include the interval from $0$ to $t_0=1/2$, using $d_B(0)=\tr B$. Integrating the interpolated numerator in~\eqref{eq:integral} by parts, using $h_2''(t)=-1/[(\ln2)t(1-t)]$, gives in bits, with $d_i=d_B(t_i)$,
\[
 -2(d_0-\tr B)-\sum_{i=0}^4m_i(d_{i+1}-d_i)
 =2\tr B-(2-m_0)d_0-\sum_{i=1}^4c_i d_i .
\]
The endpoint terms vanish because the interpolated numerator is linear near each endpoint and vanishes there. Other labels have nonnegative conditional entropy since the bit is classical. This argument places no physical constraint on the positive blocks.

\subsection{Specialization to the generation coin}
For the retained bit, $\xi=X+\alpha Y$ and $B=X/2+\alpha Y$. Hence $B-\xi/2=\alpha Y/2\succeq0$, $2\tr B-2d_0=W$, and $d_i=\alpha(1-t_i)d(u_i)$. Equations~\eqref{eq:disc} and~\eqref{eq:chord} imply
\begin{equation}\label{eq:loss}
 H(\wt\mid EJK)\ge W-\loss,\qquad
 \loss=\sum_{i=0}^4 c_i\alpha(1-t_i)B(u_i).
\end{equation}
The discarded branches have a fixed symbol. The simplification at $1/2$ just used depends on the physical coin. We retain the full expression~\eqref{eq:chord} for auxiliary operators in the sequential proof.

Combining~\eqref{eq:gain} and~\eqref{eq:loss} gives the one-round entropy difference for the processed variable,
\[
 H(\wt\mid EJK)-H(\wt\mid AJK)\ \ge\ \Delta=\gain-\loss .
\] This is the entropy balance underlying one-way reconciliation after both flags have been disclosed~\cite{dw}. A positive balance alone does not establish a rate for devices with memory.

\section{A finite PPT witness}\label{sec:witness}
We first give one set of parameters, so that the sign of the rate can be verified without taking a limit in $k$. The choice of scales is explained in Section~\ref{sec:limits}. Take
\begin{equation}\label{eq:params}
 \begin{gathered}
 k=79\,999\,999\,999,\qquad v=\alpha=\frac1{200\,000},
 \qquad\beta=\frac1{20\,000\,000},\qquad \theta=\frac1{1000},\\
 (u_0,u_1,u_2,u_3,u_4)=(0,11/4,21,480,12500).
 \end{gathered}
\end{equation}
The Bell optimum condition $(k+1)v^2=2$ holds exactly. The probabilities in~\eqref{eq:data} and the score in~\eqref{eq:bell} give
\[
 \begin{aligned}
 p&=1.5625058594\ldots\cdot10^{-17}, & x&=1.5624921875\ldots\cdot10^{-22},\\
 q&=3.7499765626\ldots\cdot10^{-6}, & W&=4.9999812502\ldots\cdot10^{-8},\\
 \mathcal I&=1.5624589846\ldots\cdot10^{-17}, &
 \mathcal I/p&=0.99997000026\ldots .
 \end{aligned}
\]
In particular $\mathcal I>0$ and Proposition~\ref{prop:ppt} proves that the state is bound entangled. Table~\ref{tab:costs} displays the five contributions to the entropy loss.

\begin{table}[htbp]
\centering\small
\caption{Discrimination bounds and their contributions to $\loss$ at~\eqref{eq:params}. The last column is in units of $10^{-24}$ bits per generation round. Entries are rounded for display.}\label{tab:costs}
\begin{tabular}{@{}crrrr@{}}
\toprule
$i$ & $u_i$ & $t_i$ & $\alpha(1-t_i)B(u_i)$ & $10^{24}c_i\alpha(1-t_i)B(u_i)$\\
\midrule
0 & 0 & 0.5000000000 & $4.687861\cdot10^{-19}$ & 9.299209\\
1 & 2.75 & 0.5000068749 & $1.564033\cdot10^{-20}$ & 2.368995\\
2 & 21 & 0.5000524945 & $6.173253\cdot10^{-22}$ & 2.120108\\
3 & 480 & 0.5011971269 & $2.448204\cdot10^{-23}$ & 2.075197\\
4 & 12500 & 0.5294117647 & $8.835561\cdot10^{-25}$ & 1.794788\\
\bottomrule
\end{tabular}
\end{table}

\begin{proposition}\label{prop:margin}
For the honest behavior at~\eqref{eq:params}, the surplus in bits per generation round obeys
\begin{equation}\label{eq:gap}
 \begin{aligned}
 1.91492\cdot10^{-23}&<\gain<1.91494\cdot10^{-23},\\
 1.76582\cdot10^{-23}&<\loss<1.76584\cdot10^{-23},\\
 1.49098\cdot10^{-24}&<\Delta=\gain-\loss<1.49099\cdot10^{-24}.
 \end{aligned}
\end{equation}
\end{proposition}
\begin{proof}
All arguments of the binary entropy are rational. To reproduce the bounds, write any positive argument of a logarithm as $2^d w$ with $1\le w<2$. For $a=(w-1)/(w+1)$, rational lower and upper bounds are
\[
 L_{99}(w)=2\sum_{j=0}^{98}\frac{a^{2j+1}}{2j+1}
 \ \le\ \ln w\ \le\ L_{99}(w)+\frac{2a^{199}}{199(1-a^2)} .
\]
This follows from the power series for $\operatorname{arctanh}$ and holds also for $w=2$. Divide by the corresponding interval for $\ln2$ and add $d$. Substitution in~\eqref{eq:gain} and~\eqref{eq:loss}, with outward bounds for each difference of slopes, gives the first two intervals. Subtracting before rounding gives the last interval. Appendix~\ref{sec:verification} provides a second computation starting from the state vectors and using binary digits of logarithms.
\end{proof}
Including the $A=0$ cell gives $W-\ec-\loss=1.49099314077\ldots\cdot10^{-24}$ bits. We use only the smaller certified $\Delta$. In particular, we avoid subtracting two conditional entropies of order $10^{-8}$ in floating-point arithmetic.

\section{Potential records and the public score}\label{sec:records}

Fix the protocol parameters before the experiment. In each of the $n$
slots Alice independently chooses generation with probability $1/2$, a
binary test with probability $1/4$ and a trit test with probability $1/4$.
Her device receives the binary question with probability $3/4$.
Only the controller knows whether it is for generation or a binary test.
Bob independently draws a uniform $j$ in every slot. Each device receives
only its current local question on a fixed schedule. Both answers are
final before either controller draws the next question. The controllers
record zero if a valid answer has not arrived by the deadline. Zero is
a valid outcome for each question. Late answers are ignored. For Alice's binary question the input, timing, deadline,
validation rule and replacement outcome $A=0$ are identical in generation
and testing. Every slot counts.

\subsection{Local data and disclosure}

The controllers can draw all local coins of Section~\ref{sec:private-bit} privately
and independently, even when a coin will go unused. In particular Bob can
compute his flag and prospective bit without knowing Alice's choice.
For the analysis combine the two local records of slot $t$ into
$X_t=(Y_t,Z_t)$. The classical label $Y_t$ is distinct from the click
operator $Y$. Denote generation, binary testing and ternary testing by
$\mathsf G,\mathsf B,\mathsf T$, respectively. The three types of label are
\[
 (\mathsf G,J,K),\qquad(\mathsf B,j,A,C),\qquad(\mathsf T,j,i,C).
\]
The mode fixes Alice's question. There are $d=4+12+18=34$ labels.
Set $y_*=(\mathsf G,1,1)$ and put $Z_t=U_t$ at $y_*$ and $Z_t=0$
elsewhere. The label distinguishes a retained zero from a forced zero.

Once all answers, flags and prospective bits are fixed, Alice draws a
mask independently of the records, devices and Eve. Its entries are
independent Bernoulli variables with sampling probability $\pi$.
She announces the selected set $\cS$ and the modes on $\cS$.
On selected tests the parties disclose $j$ and both answers. On selected
generation slots they exchange only the flags, with no separate message
for $A$ or $C$. The flags themselves can convey information, since $J=0$
implies $A=0$ and $K=0$ implies $C=1$. Bob never announces $j$ in generation.
The mode is part of the label, so the public data are precisely
$(\cS,Y_{\cS})$. Bob's word $Z_{\cS}$ has entries $Z_t$ on $\cS$ and
zeros elsewhere. All later hashes act on this $n$-bit word. Omitted records stay
private and are summed out in the proof. The timing of this selection
matters for devices with memory, as outcome-dependent disclosures can
compromise security against coherent attacks~\cite{SW}.

\subsection{An affine estimate from test data}

On a binary test set
$(\widehat x,\widehat y,\widehat q)=
4(\mathbf 1_{A=1,C=0},\mathbf 1_{A=1,C=1},\mathbf 1_{C=1})$.
On a trit test set $\widehat z=12\mathbf 1_{i=j,C=1}$, where $i$ is
Alice's answer. All unspecified entries are zero. A binary test has
probability $1/4$, with $j$ uniform, and a trit test with any given $j$
has probability $1/12$. Thus the estimators have means $(x,y,q,z)$.
Use the linear form $\loss$ in~\eqref{eq:loss} to define a score in nats,
\begin{equation}\label{eq:score}
 g(Y)=(\ln 2)\left[\mathbf 1_{Y=y_*}
 -\tfrac12\loss(\widehat x,\widehat y,\widehat q,\widehat z)\right],
 \qquad g_y=g(y).
\end{equation}
For any one-round law, $\Pr(Y=y_*)=W/2$, hence
$\E g(Y)=(\ln 2)(W-\loss)/2$. Denote the honest mean by $g_0$.
At~\eqref{eq:params}, $G_{\max}=\max_y|g_y|<75$. Indeed the only
nonzero test vectors are $(4,0,0,0)$, $(0,4,4,0)$, $(0,0,4,0)$ and
$(0,0,0,12)$, with the largest magnitude $74.16457\ldots$ on the last.

\subsection{The causal hypothesis}\label{sec:causal}

Work first in finite dimension with Eve's operations deferred. Let
$\rho_{x^n}$ be the subnormalized final reference blocks before discussion.
For an analysis prefix $h=x^{i-1}$, put
\[
 \rho^h_{yz}=\sum_{x_{i+1},\ldots,x_n}\rho_{h,(y,z),x_{i+1},\ldots,x_n}.
\]
\begin{lemma}[Stability under filtering]\label{lem:stable}
For every prefix $h$ and every common linear map $V$ on the reference,
\begin{equation}\label{eq:causal}
 T_{yz}=V\rho^h_{yz}V^\dagger,\qquad
 T_y=\sum_z T_{yz},\qquad
 \cH(T)\ \ge\ \sum_y g_y\tr T_y .
\end{equation}
Here $T$ is the tuple in~\eqref{eq:chord}. The filter may depend on $h$
but must be the same for all current $(y,z)$.
\end{lemma}

\begin{proof}
Conditioning on $h$ leaves a subnormalized joint state of the laboratories
and Eve. The prefix can omit local settings, outputs and private coins.
Keep these hidden histories in local classical registers, with subsequent
instruments controlled by the histories available to each device. Summing
over future records amounts to trace-preserving operations in the
laboratories. Thus $\rho^h_{yz}$ is already Eve's block just after slot $i$.

Choose $a>0$ so that $aV$ is a contraction. Its successful filtering
operation commutes with the current local instruments, so we may apply it
before drawing the fresh inputs and processing coins. Their joint law
is unchanged because they are independent of the entire prior state,
including the hidden histories. If $w=a^2\sum_y\tr T_y>0$, the normalized experiment thus
produces the tuple $\overline T=a^2T/w$. At any fixed prior history,
let $D_d$ be the effects of the raw binary responses, including the
failure events, and $R(a'|d)$ the controller's rule for recording $a'$.
Both binary modes give the same effects $\sum_d R(a'|d)D_d$ because
the question, timing and rule $R$ are identical. In
particular, the mode cannot affect the recorded answer via a timeout.

Let $X,Y$ now denote the no-click and click blocks of
Section~\ref{sec:single} for the normalized filtered law, with Bob's
generation input averaged privately. Including the generation probability
$1/2$, the prospective bit and the flags give
\[
 \overline T_{y_*0}=X/4,\qquad
 \overline T_{y_*1}=X/4+\alpha Y/2 .
\]
Unused coins sum out. These are precisely the blocks of
Section~\ref{sec:single} with weight $1/2$, so the simplification
of~\eqref{eq:chord} in~\eqref{eq:loss} gives
$\cH(\overline T)\ge(\ln 2)(W-\loss)/2$ for the filtered law.
This is the filtered mean score. Homogeneity gives~\eqref{eq:causal},
also immediate when $w=0$.
\end{proof}

\paragraph{Why the product table alone is insufficient.}
In Lemma~\ref{lem:stable} the sum over future operations leaves a prefix block on the reference that is independent of future choices. The controllers enforce this property by withholding each new question until the previous answers are final. AFL observe in footnote~5 of Ref.~\cite{af} that the distinction between sequential and parallel play is immaterial for their analysis. A single compatible independent realization can give an upper bound. An achievable rate requires security for every realization allowed by the protocol.

A two-round example illustrates the distinction. Take binary inputs and let the observed outputs be four independent fair bits for every input word. A device receiving both of Alice's questions at once can share a fair bit $R$ with the reference, independent of all questions, and set $a_1=R\oplus x_2$. Let the other three answers be fresh independent fair bits. The observed behavior is an exact product, yet
\[
 \Pr(a_1=R\mid x_1,x_2)=
 \begin{cases}1& x_2=0,\\0& x_2=1.\end{cases}
\]
The joint marginal of the first answer and the initial reference depends on the second question. Such an extension is impossible when $x_2$ is drawn independently after $a_1$ is recorded. This example separates the two assumptions in general. It makes no claim about the joint block measurements compatible with the particular behavior $p_\star$.

\section{Entropy of a sample drawn after the last round}\label{sec:sampling}

A later public label can reveal an earlier private bit. For example, in
a two-round classical process let the first bit be fair and its label
constant. Let the second label give the first bit and the second bit
be constant. The sum of the two entropies conditional on the past and
the current label is $\ln 2$, yet both labels together determine both
bits. With independent sampling of probability $\pi$, the conditional
entropy of the sampled bits given the sample and its labels is
$\pi(1-\pi)\ln 2$. The only contribution comes from selecting the
first round alone.

We exploit omissions in a backward induction. At each step the cost
of disclosing a label is controlled by a difference of two moments.
The same difference decreases the bound when the round is omitted.
We use two exponents so that these terms can be balanced uniformly
over the dimension of Eve's system.

All entropies in this section are in nats. We work in finite dimension.
Section~\ref{sec:security} takes the limit for the final security
criterion. We allow any finite label alphabet $\mathcal Y$ of size
$d$ with a distinguished label $y_*$ and any real score $g_y=g(y)$.
Write $G_{\max}=\max_y|g_y|$. A record is $x_i=(y_i,z_i)$ with
$z_i\in\{0,1\}$. In Section~\ref{sec:records} the fixed symbol is
encoded as zero and the score is \eqref{eq:score}.
The positive blocks $\rho_{x^n}$ on $E$ have total trace one.
A prefix block $\rho_h$ sums all extensions of $h$ and includes
the probability of $h$. Write $\rho_{h,y,z}=\rho^h_{yz}$ for
the extensions by one record. We use \eqref{eq:chord} with
$c'_0=2-m_0$, $c'_j=c_j$ for $1\le j\le4$ and
$\sum_{j=0}^4 c'_j=2-m_4$. We require this last sum to be at most five. At~\eqref{eq:params} it is less than $4.12$, by the calculation in Appendix~\ref{sec:verification}.

\begin{lemma}[Sampling with public labels]\label{lem:sampling}
Assume $\sum_{j=0}^4 c'_j\le5$ and \eqref{eq:causal} for every prefix $h$ and every filter
common to all blocks $(\rho_{h,y,z})_{y,z}$ at that prefix.
Select $\cS$ independently of the records and $E$ by including each
position independently with probability $\pi$ after all rounds.
Disclose $\cS,Y_{\cS}$. Write $Z_{\cS}$ for the sampled bits, padded
with zeros at omitted positions. Set
\[
 \alpha_0=1+s,\qquad \lambda=\frac{s}{1+s},\qquad
 \chi=C\sqrt{\pi}\,\lambda=1-\frac1b .
\]
The following conditions suffice.
\begin{equation}\label{eq:sampling-parameters}
\begin{aligned}
 &R\ge2,\qquad \delta\ge\frac{5\ln2}{R-1},\qquad
 H_{\max}\ge[2+5(R+1)]\ln2,\\
 &C\ge4(G_{\max}+6),\qquad
 L_0\ge2G_{\max}^2+2G_{\max}H_{\max}+48,\\
 &k_0\ge G_{\max}+H_{\max}+1,\qquad K_1\ge 2L_0+2k_0,\\
 &0<s,\pi\le\tfrac12,\qquad C\sqrt{\pi}\le1,\qquad
 2\chi\ln d\le1,\qquad \lambda L_0\le1,\qquad \lambda k_0\le\tfrac12,\\
 &\eta\ge 2C\sqrt{\pi}(\ln d+2)+4\delta+2K_1\lambda .
\end{aligned}
\end{equation}
Let $\Omega$ be any event determined by $\cS,Y_{\cS}$ with probability
$p_\Omega>0$ on which $\sum_{i\in\cS}g_{Y_i}\ge n\pi g_*$. Then, on the
normalized branch and for $0<\eps<1$,
\begin{equation}\label{eq:sampling-bound}
 H^\eps_{\min}(Z_{\cS}\mid E\cS Y_{\cS})_{\rho\mid\Omega}
 \ \ge\ n\pi(g_*-\eta)
       -\frac{\ln(1/p_\Omega)}{\lambda}
       -\frac{\ln(2/\eps^2)}{s}.
\end{equation}
Smoothing uses purified distance and allows subnormalized states.
\end{lemma}

For the witness of Section~\ref{sec:witness}, $d=34$ and
$G_{\max}\le75$. We take
\begin{equation}\label{eq:sampling-numbers}
\begin{aligned}
 \pi&=10^{-60}, &s&=10^{-100}, &C&=330, &\eta&=10^{-26},\\
 R&=10^{29}, &\delta&=10^{-27}, &H_{\max}&=10^{30},\\
 L_0&=10^{40}, &k_0&=10^{32}, &K_1&=10^{66}.
\end{aligned}
\end{equation}
Indeed, $4(75+6)=324$, and the required lower bound on $\eta$ is
less than $7.648\cdot10^{-27}$ using $\ln34<3.527$ and $\lambda<s$.
The remaining inequalities in \eqref{eq:sampling-parameters} follow
by substitution. In general $1<b\le1+s$, since $\chi\le\lambda$.

\paragraph{Proof strategy.}
For a fixed transcript the quantity to control is an optimized R\'enyi moment of the private word. We remove its last bit using an operator bound that holds for every choice of the optimizing state. This changes the reference blocks at the preceding depth. To apply the physical hypothesis to these auxiliary blocks, we compare them with a common filtering of the physical blocks. The cost of this comparison can be paid from the decrease in the moment on omitted rounds. We first prove the local estimates and then carry out the induction.

\subsection{Operator bounds stable under summation}

The induction will use auxiliary positive tuples $T=(T_{yz})$ with
no physical constraints. Write $T_y=\sum_z T_{yz}$,
$\xi=T_{y_*}$ and $B=T_{y_*1}$. The full chord \eqref{eq:chord}
is essential here. For instance, if $B=0$ and $\tr\xi=1$, the bit
is certain at $y_*$. Replacing $2\tr B-2\tr(B-\xi/2)_+$ by
$\tr\xi$ would incorrectly assign it one bit.

Choose operators $P_j\succeq0$ with $P_j\succeq B-t_j\xi$ and set
\[
 H_{y_*}=(\ln2)\left(2B-\sum_{j=0}^4 c'_j P_j\right),
 \qquad H_y=0\quad(y\ne y_*).
\]
Projecting onto the positive spectral subspace of $B-t_j\xi$ gives
$\tr P_j\ge\tr(B-t_j\xi)_+$. Thus $\tr H_{y_*}\le\cH(T)$.
Both order constraints persist under sums of tuples and common
congruences. In particular $\tr H_y$ after these operations still
lower bounds the conditional entropy of the bit at label $y$,
weighted by the transformed mass of that label. For $y\ne y_*$
this uses nonnegativity of the conditional entropy of a classical bit.

We also need a uniform order bound. Taking the positive part directly
can fail. For $0<e<1$ let
\[
 \xi=\begin{pmatrix}1&0\\0&e^2\end{pmatrix},\qquad
 B=\tfrac12\begin{pmatrix}1&e\\e&e^2\end{pmatrix},\qquad
 (B-\xi/2)_+=\tfrac e4\begin{pmatrix}1&1\\1&1\end{pmatrix}.
\]
Here $0\preceq B\preceq\xi$, but domination of the last matrix by
a multiple of $\xi$ requires a factor at least $1/(4e)$.

Fix any $W$ invertible on the support of $\sum_y T_y$. We claim that
the $P_j$ can be chosen so that
\begin{equation}\label{eq:majorants}
 \pm H_y\preceq H_{\max}T_y,\qquad
 \tr W H_{y_*}W^\dagger
 \ge \cH(WTW^\dagger)-\delta\tr W\xi W^\dagger ,
\end{equation}
where congruence acts on every block. Work temporarily in the
coordinates transformed by $W$. If $\xi=0$ take $P_j=0$. Otherwise,
on its support put
\[
 D_j=\xi^{-1/2}(B-t_j\xi)\xi^{-1/2},\qquad
 L_j=\xi^{-1/2}(B-t_j\xi)_+\xi^{-1/2}.
\]
We have $-\Id\preceq D_j\preceq\Id$ and $L_j\succeq0,D_j$.
By order reversal under inversion, $f(x)=R-R^2/(R+x)$ is operator
monotone on $(-R,\infty)$. Since $x-f(x)=x^2/(R+x)$,
\[
 f(L_j)\succeq f(D_j)\succeq D_j-\Id/(R-1),\qquad
 0\preceq f(L_j)\preceq L_j,\qquad f(L_j)\preceq R\Id .
\]
Consequently $P_j=\xi^{1/2}[f(L_j)+\Id/(R-1)]\xi^{1/2}$ satisfies
both constraints, is bounded by $(R+1)\xi$, and has trace at most
$\tr(B-t_j\xi)_++\tr\xi/(R-1)$. Pull these operators back by
$W^{-1}$. Summing with weights $c'_j$ proves \eqref{eq:majorants}.
Only the chosen $W$ needs the trace approximation. Subsequent sums
and common congruences use the order constraints alone.

\subsection{Eliminating a private letter}

For each of a collection of tuples indexed by $h$, fix the operators
above and define
\[
 \tau_{h,y}=(1+5s^2)T_{h,y}-\lambda H_{h,y}\succeq0 .
\]
Positivity follows from $\lambda H_{\max}\le1/2$. For any subcollection
of indices, any fixed $y$ and every common $K$ we have
\begin{equation}\label{eq:collapse}
 \sum_z\tr\left[K\left(\sum_h T_{h,y,z}\right)K^\dagger\right]^{\alpha_0}
 \le\tr\left[K\left(\sum_h\tau_{h,y}\right)K^\dagger\right]^{\alpha_0}.
\end{equation}
In particular the choices of the $\tau_{h,y}$ precede both the
selection of indices and the choice of $K$.

To prove this, put $A_z=K(\sum_h T_{h,y,z})K^\dagger$,
$A=\sum_z A_z$, $a=\tr A^{\alpha_0}$ and
$J=K(\sum_h H_{h,y})K^\dagger$. If $a=0$ the claim follows at once.
Otherwise form
\[
 P_z=A^{s/2}A_z A^{s/2}/a,\quad P=A^{\alpha_0}/a,\quad
 \upsilon=\bigoplus_z P_z,\quad \gamma=\Id_Z\otimes P .
\]
Then $\upsilon\preceq\gamma$, $\tr\upsilon=1$ and $\tr\gamma=2$.
All inverse powers below act on supports. Since
$\lambda\alpha_0=s$, the sandwich by $\gamma^{-\lambda/2}$
has blocks $a^{-1/\alpha_0}A_z$. The Araki--Lieb--Thirring
inequality~\cite{Araki} gives
\[
 \frac{\sum_z\tr A_z^{\alpha_0}}{a}
 =\tr(\gamma^{-\lambda/2}\upsilon\gamma^{-\lambda/2})^{\alpha_0}
 \le\tr\upsilon^{1+s}\gamma^{-s}=\E e^{sL}.
\]
In eigenbases of $\upsilon,\gamma$ with eigenvalues $u_i,\gamma_j$,
take $L=\ln u_i-\ln\gamma_j$ with probabilities
$u_i|\langle i|j\rangle|^2$, omitting zero weights. Then
$\E L=-H(Z|E)_\upsilon$ and $\E e^{-L}\le\tr\gamma=2$.
Moreover $\E e^L=\tr(\upsilon\gamma^{-1}\upsilon)\le1$ because
$D=\gamma^{-1/2}\upsilon\gamma^{-1/2}$ satisfies $D^2\preceq D$.
For $0\le w\le1/2$,
$L^2e^{wL}\le3(e^L+e^{-L})$, as follows by maximizing
$x^2 e^{-x/2}$ for $x\ge0$. Taylor's formula therefore gives
\[
 \E e^{sL}\le1-sH(Z|E)_\upsilon+\tfrac92s^2.
\]
Feasibility after summation and congruence by $A^{s/2}K/\sqrt a$
gives $aH(Z|E)_\upsilon\ge\tr A^s J$. By convexity of the trace
power, the right side of \eqref{eq:collapse} is at least
\[
 a+\alpha_0\tr A^s(5s^2 A-\lambda J)
 =(1+5\alpha_0 s^2)a-s\tr A^sJ ,
\]
which dominates the bound just obtained. The derivative of
$x^{1+s}$ at zero is zero, so the tangent also applies to singular $A$.

\subsection{A common filter for the physical tuple}

At a fixed prefix write $\rho_l$ for the physical blocks,
$l=(y,z)$, and take arbitrary positive $\sigma_l$ with
$\supp\sigma_l=\supp\rho_l$. Omit zero blocks and denote sums
by dropping indices. The zero tuple is trivial. For positive
$U,V$ with $\supp U\subseteq\supp V$ define
\[
 Q_b(U\mid V)=\tr(V^{-\chi/2}UV^{-\chi/2})^b,\qquad Q_b(0\mid0)=0 .
\]
Set
\[
\begin{aligned}
 A&=\rho^{-\chi/2}\sigma\rho^{-\chi/2},&
 A_l&=\rho_l^{-\chi/2}\sigma_l\rho_l^{-\chi/2},\\
 M&=\tr A^b,\qquad N=\sum_l\tr A_l^b,&
 D&=N-M,\qquad W=A^{(b-1)/2}\rho^{-\chi/2}.
\end{aligned}
\]
The operator $W$ is invertible on the aggregate support.
We claim that $D\ge0$ and that a \emph{single} $V$ satisfies
\begin{equation}\label{eq:common-filter}
 \sum_l\|W\sigma_lW^\dagger-V\rho_lV^\dagger\|_1
 \le 2\sqrt{M(1-\chi)D/\chi}.
\end{equation}

On $0\le\Re w\le1$ consider the direct sum $F(w)=\bigoplus_lF_l(w)$
of Hilbert--Schmidt matrices
\[
 F_l(w)=A^{bw/2}\rho^{-w/2}\rho_l^{w/2}A_l^{b(1-w)/2}.
\]
Complex powers are extended by zero off their supports.
At $w=\chi$, $b(1-\chi)=1$ gives
$F_l(\chi)F_l(\chi)^\dagger=W\sigma_lW^\dagger$, hence
$\|F(\chi)\|_2^2=M$. At $w=\ii u$, imaginary powers act unitarily
on the respective supports and each block support lies in the
aggregate one. Thus $\|F(\ii u)\|_2^2=N$. At $w=1+\ii u$,
the product of $A_l^{-\ii bu/2}$ with its adjoint projects onto
$\supp\rho_l$ by support equality. It follows that
\[
 F_l(1+\ii u)F_l(1+\ii u)^\dagger=V(u)\rho_lV(u)^\dagger,\qquad
 V(u)=A^{b(1+\ii u)/2}\rho^{-(1+\ii u)/2}.
\]
Summing yields $\|F(1+\ii u)\|_2^2=M$.

The bounded analytic function $F$ has boundary mean $F(\chi)$
under harmonic measure at $\chi$. This follows componentwise by
mapping the strip to a disk centered at the image of $\chi$ and
using bounded convergence in the mean value formula. The two
ends of the strip have measure zero. Applying the same formula
to $\Re w$ gives boundary masses $1-\chi$ and $\chi$. Therefore
\[
 \E_{\partial}\|F-F(\chi)\|_2^2
 =(1-\chi)N+\chi M-M=(1-\chi)D .
\]
This proves $D\ge0$. Some point $1+\ii u$ on the right boundary
has squared distance at most $(1-\chi)D/\chi$. Apply
$\|UU^\dagger-VV^\dagger\|_1\le
(\|U\|_2+\|V\|_2)\|U-V\|_2$ to the two direct sums at this point
and at $\chi$. This proves \eqref{eq:common-filter} for $V=V(u)$.
Using the direct sum ensures that the same boundary point works
for the whole current tuple, as required by \eqref{eq:causal}.

\subsection{The cost of disclosing the label}

Use \eqref{eq:majorants} for $T_l=\sigma_l$ with the $W$ above.
The chord is Lipschitz with constant at most
$(2+\sum_j c'_j)\ln2<6$ in the sum of block trace norms.
Indeed $|\tr X_+-\tr Y_+|\le\|X-Y\|_1$ by the variational formula,
and $B-t_j\xi=(1-t_j)T_{y_*1}-t_jT_{y_*0}$.
By \eqref{eq:causal} applied to $V\rho_lV^\dagger$,
\eqref{eq:common-filter} and $\tr W\sigma_{y_*}W^\dagger\le M$,
\[
 \tr W\left(\sum_y g_y\sigma_y-H_{y_*}\right)W^\dagger
 \le\delta M+2(G_{\max}+6)\sqrt{M(1-\chi)D/\chi}.
\]
Define $\tau'_y=e^{\lambda g_y}\tau_y$ and
$\sum_y\tau'_y=\sigma+\lambda B'$. Then
\[
 \pm\left(B'-\sum_y g_y\sigma_y+H_{y_*}\right)
 \preceq L_0\lambda\sigma,\qquad \pm B'\preceq k_0\sigma .
\]
Indeed $|\lambda g_y|\le1/2$ and $s\le2\lambda$. In the expansion
of $\tau'_y$ the exponential remainder on $\sigma_y$, the change
in the multiplier of $-\lambda H_y$, and the term
$5s^2 e^{\lambda g_y}\sigma_y$ are bounded in both directions
by $\lambda^2\sigma_y$ times $2G_{\max}^2$, $2G_{\max}H_{\max}$
and $48$, respectively. Use $\lambda L_0\le1$ for the second bound.

For $\pm J\preceq k_0 A$ put $f(t)=\tr(A+tJ)^b$ and
$T=\tr A^{b-1}J$. Since $0\preceq A+J/k_0\preceq2A$, operator
monotonicity of $x^{b-1}$ gives
$f(1/k_0)\le2^{b-1}(M+T/k_0)$ by taking the trace against
$A+J/k_0$. Convexity on $[0,1/k_0]$, $|T|\le k_0M$ and
$2^{b-1}\le b$ give
\[
\begin{aligned}
 f(\lambda)-M-b\lambda T
 &\le k_0\lambda M\big[(2^{b-1}-1)+|2^{b-1}-b|\big]\\
 &=k_0\lambda(b-1)M\le2k_0\lambda^2 M .
\end{aligned}
\]
This estimate is uniform down to zero eigenvalues. Taking
$J=\rho^{-\chi/2}B'\rho^{-\chi/2}$ gives $T=\tr WB'W^\dagger$.
Using $b\le2$ and \eqref{eq:sampling-parameters} now yields
\begin{equation}\label{eq:local-moment}
 Q_b\left(\sum_y\tau'_y\ \middle|\ \rho\right)
 \le M+\lambda\left(2\delta M+C\sqrt{MD/\chi}+K_1\lambda M\right).
\end{equation}
The same bound holds for the sum over prefixes, with $M,N,D$
replaced by their sums, by Cauchy--Schwarz on the square roots.

\subsection{Backward induction over the records}

For positive blocks $\omega_z$ on $E$ define the homogeneous quantity
\[
 \cN(\omega)=\inf_{\gamma\succ0,\ \tr\gamma=1}
 \left[\sum_z\tr(\gamma^{-\lambda/2}\omega_z
                       \gamma^{-\lambda/2})^{\alpha_0}\right]^{1/\alpha_0}.
\]
The index $z$ may be a word. When a classical register $c$ is added
to the conditioning system, the resulting quantity is
$\sum_c\cN(\omega_c)$ for the corresponding blocks $\omega_c$,
including their masses. Indeed, data processing for the sandwiched
R\'enyi divergence under dephasing of $c$~\cite{Tom} allows a
block diagonal trial state. For $a_c=\cN(\omega_c)$, H\"older gives
\[
 \inf_{\substack{p_c>0\\ \sum_c p_c=1}}
 \left(\sum_c p_c^{-s}a_c^{1+s}\right)^{1/(1+s)}=\sum_c a_c ,
\]
using weights proportional to $a_c$ and taking limits at zero.
Only the upper bound from these trial states is needed below.

At depth $m$ use the physical marginal on $x^m$.
For any auxiliary blocks with
$\supp\sigma_{x^m}\subseteq\supp\rho_{x^m}$ put
\[
 \Phi_m(\sigma)=\E_{\cS}\sum_{y_{\cS}}
 e^{\lambda\sum_{i\in\cS}g_{y_i}}
 \cN(\sigma_{Z_{\cS},y_{\cS},E}),
\]
where $\cS$ samples the first $m$ positions and all omitted records
are summed out inside each block. We prove
\begin{equation}\label{eq:sampling-induction}
 \Phi_m(\sigma)\le B_0^m
 \left(\sum_{x^m}Q_b(\sigma_{x^m}\mid\rho_{x^m})\right)^{1/b},
 \qquad B_0=e^{\pi\lambda\eta}.
\end{equation}
For $m=0$ the single-block quantity is $\tr\sigma$ by H\"older
and a trial state proportional to $\sigma$ on its support, with
full-rank approximation if necessary. Since $\tr\rho=1$,
\[
 \tr\sigma=\tr[(\rho^{-\chi/2}\sigma\rho^{-\chi/2})\rho^\chi]
 \le Q_b(\sigma\mid\rho)^{1/b}.
\]

Suppose the claim holds at depth $m-1$ for every family with
support inclusion. At depth $m$ first assume equal supports.
At each $h=x^{m-1}$ construct $\tau_{h,y}$ and $\tau'_{h,y}$
from the complete tuple $(\sigma_{h,y,z})_{y,z}$ as above.
These choices are independent of the earlier sample and of the
trial state in $\cN$. If round $m$ is omitted we simply sum out
$(y,z)$, obtaining $\sigma^{<m}$.

If round $m$ is sampled, fix its label $y$, the earlier sample
and its public labels. For each earlier sampled private word $r$
let $\mathcal P_r$ be the set of all prefixes consistent with
these data and $r$. For this fixed transcript take \emph{one}
$\gamma$ for all $(r,z)$ and put $K=\gamma^{-\lambda/2}$.
Summing \eqref{eq:collapse} over $r$ gives
\[
 \sum_{r,z}\tr\left[K\left(\sum_{h\in\mathcal P_r}\sigma_{h,y,z}\right)
                      K^\dagger\right]^{\alpha_0}
 \le
 \sum_r\tr\left[K\left(\sum_{h\in\mathcal P_r}\tau_{h,y}\right)
                      K^\dagger\right]^{\alpha_0}.
\]
Now take the $1/\alpha_0$ power and the infimum over $\gamma$.
Homogeneity absorbs $e^{\lambda g_y}$ into the blocks. Independent
sampling therefore gives
\[
 \Phi_m(\sigma)\le(1-\pi)\Phi_{m-1}(\sigma^{<m})
             +\pi\sum_y\Phi_{m-1}(\tau'_y),
 \qquad \tau'_y=(\tau'_{h,y})_h .
\]
Each term uses the same physical marginal $(\rho_h)_h$.
Indeed $\supp\tau'_{h,y}\subseteq\supp\sigma_{h,y}
\subseteq\supp\rho_h$ by \eqref{eq:majorants}.

Write $M,N,D$ for the sums over $h$ in \eqref{eq:local-moment}.
Induction bounds the omission term by
$(1-\pi)B_0^{m-1}M^{1/b}$. For inclusion, apply induction for
each $y$, then H\"older over $y$ at cost $d^{1-1/b}=d^\chi$.
For $R_y=\rho_h^{-\chi/2}\tau'_{h,y}\rho_h^{-\chi/2}$,
operator monotonicity gives
\[
 \sum_y\tr R_y^b\le\sum_y\tr R_y\left(\sum_jR_j\right)^{b-1}
 =\tr\left(\sum_j R_j\right)^b .
\]
Thus \eqref{eq:local-moment} applies to the combined moment.
If $N=0$ all auxiliary blocks vanish. Otherwise put $x=D/N\in[0,1]$.
Dividing by $B_0^{m-1}N^{1/b}$ bounds the induction factor by
\[
 (1-\pi)(1-x)^{1/b}+
 \pi d^\chi\big[1+\lambda(2\delta+C\sqrt{x/\chi}+K_1\lambda)\big]^{1/b}.
\]
Use concavity, $(1-\pi)/b\ge1/4$ and
$d^\chi\le1+2\chi\ln d\le2$. The terms depending on $x$ are then
bounded by
\[
 \sup_{x\ge0}\left(-x/4+2\pi\lambda C\sqrt{x/\chi}\right)
 =4\pi^2\lambda^2 C^2/\chi .
\]
The negative term comes from the omitted round. Substituting
$\chi=C\sqrt\pi\,\lambda$ bounds the full factor by
\[
 1+\pi\lambda\big[2C\sqrt\pi(\ln d+2)+4\delta+2K_1\lambda\big]\le B_0 .
\]
Finally, for support inclusion at depth $m$ apply the equal-support
result to $\sigma+u\rho$, $u>0$. This only increases $\Phi_m$ by
monotonicity of $\tr X^{1+s}$ in the positive order for each
trial state. This follows by eigenvalue monotonicity and requires no
operator monotonicity of $X^{1+s}$. The right side of \eqref{eq:sampling-induction}
converges on the fixed physical supports as $u\downarrow0$.
This completes the induction at every depth.

\subsection{Conditioning and smoothing}

Let $c=(\cS,y_{\cS})$, $G_c=\sum_{i\in\cS}g_{y_i}$ and
$\omega_c=q(\cS)\rho_{Z_{\cS},y_{\cS},E}$, where
$q(\cS)=\pi^{|\cS|}(1-\pi)^{n-|\cS|}$. The physical block already
contains the label probability. At $\sigma=\rho$ the sum of
moments in \eqref{eq:sampling-induction} is one. Hence
\[
 \sum_c e^{\lambda G_c}\cN(\omega_c)\le B_0^n,\qquad
 \sum_{c\in\Omega}\cN(\omega_c/p_\Omega)
 \le p_\Omega^{-1}e^{-n\pi\lambda(g_*-\eta)}.
\]
We have used only the public parameter event $\Omega$.
Verification occurs later. On a normalized state, the optimized
sandwiched conditional entropy $H^\uparrow_{\alpha_0}$ equals
$-\lambda^{-1}\ln\cN$ with all public registers included in the
conditioning system. Applying this identity to the second inequality
gives the first two terms of \eqref{eq:sampling-bound}.

We give a self-contained proof of a slightly weaker consequence of
Lemma~B.10 of Dupuis, Fawzi and Renner~\cite{DFR}. For order $1+s$,
their min-entropy bound uses the penalty
$-\ln(1-\sqrt{1-\eps^2})/s$ in nats. Since
$1-\sqrt{1-\eps^2}\ge\eps^2/2$, the larger penalty
$\ln(2/\eps^2)/s$ suffices for~\eqref{eq:sampling-bound}.

Let $R_0$ be a
normalized state on the private word and its side information.
For any full-rank density operator $\gamma$ on the latter let
$T=\Id_Z\otimes\gamma$ and put
\[
 Q=\tr(T^{-\lambda/2}R_0T^{-\lambda/2})^{1+s},\qquad
 a=(2Q/\eps^2)^{1/s},\qquad P=\mathbf1_{\{R_0-aT>0\}} .
\]
For $p=\tr PR_0$ and $q=\tr PT$, H\"older and the
Araki--Lieb--Thirring inequality give
\[
 p\le Q^{1/(1+s)}
 \left[\tr(T^{\lambda/2}PT^{\lambda/2})^{1/\lambda}\right]^\lambda
 \le Q^{1/(1+s)}q^\lambda .
\]
As $q\le p/a$, we obtain
$\tr\Lambda\le p\le Q/a^s=\eps^2/2$ for $\Lambda=(R_0-aT)_+$.
Set $U=aT+\Lambda\succeq R_0$ and $K=(aT)^{1/2}U^{-1/2}$.
Then $K^\dagger K\preceq\Id$ and
$\widetilde R_0=KR_0K^\dagger\preceq aT$. Moreover,
\[
\begin{aligned}
 2\Re\tr R_0(\Id-K)
 &=\tr R_0(\Id-K^\dagger K)+\tr R_0(\Id-K)^\dagger(\Id-K)\\
 &\le\tr\Lambda+\|\sqrt U-\sqrt{aT}\|_2^2\le2\tr\Lambda .
\end{aligned}
\]
The first bound replaces $R_0$ by $U$ against positive operators.
The second follows by expanding the square and using
$\sqrt U\succeq\sqrt{aT}$. Applying $K$ to a purification of $R_0$
gives overlap of modulus at least $\Re\tr R_0K\ge1-\eps^2/2$,
so the purified distance is at most $\eps$. By the defining
operator bound for min-entropy, $H^\eps_{\min}\ge-\ln a$.
Optimizing over $\gamma$ yields
\[
 H^\eps_{\min}\ge H^\uparrow_{1+s}-\frac{\ln(2/\eps^2)}s .
\]
This proves Lemma~\ref{lem:sampling}.\hfill$\square$

\begingroup
\linespread{1.00}\selectfont
\setlength{\abovedisplayskip}{7pt plus 2pt minus 2pt}
\setlength{\belowdisplayskip}{7pt plus 2pt minus 2pt}
\setlength{\belowdisplayshortskip}{5pt plus 1pt minus 1pt}
\section{Reconciliation, extraction and security}\label{sec:security}

We prove Theorem~\ref{thm:main} using~\eqref{eq:params}
and~\eqref{eq:sampling-numbers}. In this section entropies and message
lengths are in bits. The score and its tolerance $\eta$ remain in nats.
Unadorned $W,\loss,\ec$ and $\Delta$ refer to the honest law.

\subsection{The remaining public discussion}\label{subsec:public-discussion}

The controllers abort unless the public event
\begin{equation}\label{eq:test}
 \Omega=\left\{\sum_{i\in\cS}g(Y_i)\ge n\pi(g_0-\eta)\right\}
\end{equation}
occurs. Write $A_*=A$ in generation and use a third, dummy symbol on
tests. Tests have a fixed bit and the flags distinguish $\perp$ from
a retained zero in generation. Hence, writing $\mathsf G$ for the
generation event,
\[
 H_{\rm hon}(Z\mid A_*Y)
 =\Pr(\mathsf G)\,H_{\rm hon}(\wt\mid A,J,K,\mathsf G)=\ec/2 .
\]
This honest coding cost sets the lengths without any independence
assumption on adversarial outputs. Set $\nu=10^{-26}$ bits and
\[
 L_{\rm bin}=\left\lceil n\pi(\ec/2+\nu)\right\rceil,\qquad
 L_{\rm tag}=\left\lceil 3\log_2 n\right\rceil,\qquad
 \ell=\left\lfloor 6\cdot10^{-85}n\right\rfloor .
\]
For each of the three hashes Bob draws a fresh public seed independently
of all prior data and quantum systems. We use uniform binary matrices over
$\mathbb F_2$ with $n$ columns and the specified number of rows. The seed
specifies the matrix. Distinct inputs collide with probability $2^{-r}$
for $r$ rows.

\begin{enumerate}
\item Bob sends the bin seed for $M_{\rm bin}$ and
$s_{\rm bin}=M_{\rm bin}Z_{\cS}$. Alice searches for a unique $n$-bit
word $\widehat Z$ with the prescribed zeros, $M_{\rm bin}\widehat Z=s_{\rm bin}$ and
\begin{equation}\label{eq:cutoff}
 |\cS| H_{\rm emp}(\widehat Z\mid A_*Y)\le n\pi(\ec/2+\nu/2).
\end{equation}
The empirical law uses the proposed bits and Alice's side data on
$\cS$ only, with the left side taken as zero for an empty sample.
By the agreed deadline Alice fixes the unique candidate or privately
records failure if there are zero or multiple candidates.
\item At the scheduled time after this deadline, regardless of Alice's
search result, Bob draws the verification matrix $M_{\rm tag}$ and sends
its seed and $t_{\rm tag}=M_{\rm tag}Z_{\cS}$. Alice always returns exactly
one bit $b_{\rm acc}$. It is one precisely when decoding succeeded and
$M_{\rm tag}\widehat Z=t_{\rm tag}$. Thus $F_{\rm acc}=\Omega\cap\{b_{\rm acc}=1\}$.
\item Upon acceptance Bob sends the extraction seed and both parties
hash their respective words to $\ell$ bits. Otherwise both abort.
\end{enumerate}

\paragraph{Correctness for arbitrary sequential devices.}
Let $D$ denote the event that the test passed and Alice fixed a unique
candidate different from Bob's word. Condition on the classical history
just before the tag seed. On $D$ the difference
$\widehat Z\oplus Z_{\cS}$ is fixed and nonzero. Its inner product with
each fresh independent uniform row of $M_{\rm tag}$ is a fair bit.
A decoding failure always leads to rejection. Averaging over histories gives
\[
 \Pr(F_{\rm acc}\land\widehat Z\ne Z_{\cS})
 =2^{-L_{\rm tag}}\Pr(D)\le 2^{-L_{\rm tag}}\le n^{-3}.
\]
This bounds the joint probability of acceptance and disagreement.
Conditioning on acceptance need not preserve the bound.

The full transcript $T$ consists of $(\cS,Y_{\cS})$ and the public
messages above. The test decision follows from the first two registers.
Fixed schedules and padding, with predetermined dummy messages after
abort, conceal the search outcome and running time beyond the explicit
decision. Alice sends no readiness signal. A finite worst-case deadline
suffices since there are finitely many possible inputs to the search
at fixed $n$. We impose no efficiency requirement.

\paragraph{Exact comparisons.}
All decisions use the exact scores, $g_0$, $\ec$, matrix dimensions and
cutoffs. For the rational witness, bit lengths and type entropy comparisons
involve rational linear combinations of base-two logarithms of positive
rationals and rational constants. Write~\mbox{$1=\log_2 2$} and clear
denominators to compare rational products, including equality cases.
In~\eqref{eq:test}, the factor $\ln 2$ in~\eqref{eq:score} converts the
base-two logarithms to natural ones. Equality would imply, after clearing
denominators, that $\ln r$ is a nonzero rational for some positive rational
$r$, since $n\pi\eta>0$. This contradicts the transcendence of $e$.
Thus refining rigorous intervals decides the test. Appendix~\ref{sec:protocol-steps}
illustrates the precision needed for the finite example.

\subsection{Honest success}\label{sec:honest-success}

For independent honest trials, $|\cS|/(n\pi)\to1$ and the empirical
sample law converges in probability to the honest law. Hence both
\eqref{eq:test} and~\eqref{eq:cutoff} for the true word hold with
probability tending to one. For fixed side data, a conditional type
contains at most $2^{|\cS| H_{\rm emp}(Z\mid A_*Y)}$ words by the
multinomial bound applied in each side cell. There are at most
$(n+1)^{204}$ joint types since the alphabet size is $2\cdot3\cdot34$.
A union bound over competing words satisfying~\eqref{eq:cutoff} gives
collision probability at most
\[
 (n+1)^{204}2^{-n\pi\nu/2}.
\]
Thus $\Pr_{\rm hon}(F_{\rm acc})\to1$.

\subsection{Entropy after public communication}

Let $p_\Omega=\Pr(\Omega)$ be the probability of passing parameter
estimation for the strategy under consideration. Only the proof
distinguishes the following cases. The controllers check~\eqref{eq:test}
without needing to know $p_\Omega$. If $p_\Omega<n^{-2}$, then
$F_{\rm acc}\subseteq\Omega$ gives
$\eps_{\rm tot}(n)\le\Pr(F_{\rm acc})\le p_\Omega$.

For $p_\Omega\ge n^{-2}$ work on the normalized state $\rho\mid\Omega$ with
$\eps=n^{-2}$. By~\eqref{eq:causal}, Lemma~\ref{lem:sampling} applies
with $g_*=g_0-\eta$. In bits,~\eqref{eq:sampling-bound} gives
\[
 \begin{aligned}
 H^\eps_{\min}(Z_{\cS}\mid E\cS Y_{\cS})_{\rho\mid\Omega}
 &\ge n\pi\left(\frac{W-\loss}{2}-\frac{2\eta}{\ln 2}\right)-B_n,\\
 B_n&=\frac{2\log_2 n}{\lambda}+\frac{1+4\log_2 n}{s}.
 \end{aligned}
\]
One $\eta$ accounts for the threshold, the other for sampling.

Up to deterministic padding the transcript through Alice's decision on
$\Omega$ is
\[
 T_0=(\cS,Y_{\cS},M_{\rm bin},s_{\rm bin},M_{\rm tag},t_{\rm tag},b_{\rm acc}).
\]
The event $\Omega$ precedes both seed choices. The two seeds remain
mutually independent and independent of the sampled state on $\Omega$.
For entropy accounting we can adjoin them before either hash is
computed. The syndrome, tag and decision, including Alice's one bit
based on private data, cost at most $L_{\rm bin}+L_{\rm tag}+1$ bits
jointly. This follows from the classical leakage
bound~\cite[Lemma~6.18]{Tom}. Equivalently, a smoothed marginal extends
at the same purified distance to the registers carrying the actual messages
by~\cite[Corollary~3.14]{Tom}, followed by dephasing those registers.
Indeed, each classical message block of the extension is dominated by the sum of the blocks. An operator bound for the sum therefore holds for the extension with an extra identity on the message register. Normalizing this identity costs precisely the logarithm of its dimension.
Using~\eqref{eq:gain}, we obtain
\begin{equation}\label{eq:post-leak}
 \begin{aligned}
 m&=H^\eps_{\min}(Z_{\cS}\mid ET_0)_{\rho\mid\Omega}\\
 &\ge n\pi\left(\frac{W-\loss}{2}-\frac{2\eta}{\ln2}\right)
       -B_n-L_{\rm bin}-L_{\rm tag}-1\\
 &\ge n R_{\rm sec}-B_n-3-3\log_2 n ,
 \end{aligned}
\end{equation}
where by~\eqref{eq:gap}
\begin{equation}\label{eq:rate-margin}
 R_{\rm sec}=\pi\left(\frac{\Delta}{2}-\frac{2\eta}{\ln2}-\nu\right)
 >10^{-60}\left(\frac{1.49098\cdot10^{-24}}2
 -\frac{2\cdot10^{-26}}{\ln2}-10^{-26}\right)>7.06\cdot10^{-85}.
\end{equation}

Equation~\eqref{eq:post-leak} bounds $m$ on the joint state conditioned
on $\Omega$, before restricting to verification success. The register
$T_0$ includes Alice's decision. The bound gives no pointwise guarantee
for any particular value of $T_0$.

\subsection{An agreed pair with the actual public marginal}

For the proof, append the independent extraction seed and let Bob compute
a virtual key even on verification failure. Write $T'$ for the resulting
transcript. By quantum leftover hashing~\cite[Theorem~6]{LH},
\[
 \tfrac12\left\|\rho_{K_BET'\mid\Omega}-
  2^{-\ell}\Id_{K_B}\otimes\rho_{ET'\mid\Omega}\right\|_1
 \le 2\eps+2^{(\ell-m)/2}.
\]
Indeed the theorem gives half this bound with an optimized marginal.
Tracing out $K_B$ bounds the distance from that marginal to the actual
one, so the triangle inequality gives the display.

Project both states onto the accepting decision, keeping subnormalized
states, and multiply by $p_\Omega$. This operation is contractive and on
acceptance $T'=T$. Copying Bob's classical key into Alice's register
gives the ideal pair on the ideal side. On the real side restoring
Alice's actual key costs at most $n^{-3}$ in weighted distance. Thus
for $p_\Omega\ge n^{-2}$,
\[
 \eps_{\rm tot}(n)\le 2n^{-2}+2^{(\ell-m)/2}+n^{-3}
 \le 3n^{-2}+n^{-3},
\]
where the last inequality follows from~\eqref{eq:post-leak}
and~\eqref{eq:rate-margin} for all sufficiently large $n$.
Combining the two cases gives the uniform bound
$3n^{-2}+n^{-3}$ without division by the probability of passing verification.

\subsection{Normal states and arbitrary local memory}\label{subsec:normal-states}

Eve receives only the public messages and has no influence on the
laboratories during the protocol. Her successive operations, including
adaptive processing of her own records, compose to a channel controlled
by $T$. It can be applied at the end to both states in~\eqref{eq:security}.

For fixed $n$, approximate the initial normal state of both devices and
Eve in trace distance $\zeta$ by its normalized projection onto a product
of finite-dimensional subspaces. To account also for memory created
during the calls, pull the cumulative effect of each local history $h$
back to the initial space and compress it to the chosen subspace.
The compressed effects satisfy
\[
 F_\emptyset=\Id,\qquad
 \sum_a F_{hxa}=F_h,\qquad \supp F_{hxa}\subseteq\supp F_h
\]
for each next question $x$. Indeed summing the instrument over answers
is trace preserving. Write $\Pi_h$ for the support projection of $F_h$.
Using inverses on supports, set
\[
 L_{a\mid hx}=\sqrt{F_{hxa}}\,F_h^{-1/2},\qquad
 \sum_a L_{a\mid hx}^\dagger L_{a\mid hx}=\Pi_h .
\]
Add $\Id-\Pi_h$ as a separate Kraus operator for one fixed answer.
On the reachable branch it vanishes, and
$L_{a\mid hx}\sqrt{F_h}=\sqrt{F_{hxa}}\Pi_h=\sqrt{F_{hxa}}$.
Inductively the cumulative Kraus operator is $\sqrt{F_h}$.
The history tree is finite. Applying this construction on each side
reproduces all joint records and Eve's blocks exactly for the projected
state, since these blocks depend only on the two cumulative effects.

For the original instruments the initial approximation changes the real
accepted state by at most $\zeta$ and its ideal counterpart by at most
$\zeta$, by contractivity and use of the actual accepted marginal.
The error in~\eqref{eq:security} therefore changes by at most $2\zeta$.
We take $\zeta\downarrow0$ in this weighted bound at fixed $n$, before
taking $n\to\infty$. This avoids any continuity assumption for states
conditioned on rare events. In particular the inverse powers used in the proof of Lemma~\ref{lem:sampling} are only needed in finite dimension. This completes the proof of Theorem~\ref{thm:main}.\hfill$\square$

\subsection{An explicit block length}\label{subsec:finite}

Take $n=10^{192}$, so $n\pi=10^{132}$ and $\ell=6\cdot10^{107}$. The exact lengths in Section~\ref{subsec:public-discussion} give $L_{\rm tag}=1914$ and $L_{\rm bin}\simeq 2.49999062510547879445\cdot10^{124}$. Appendix~\ref{sec:verification} certifies the integer ceiling.

Here $B_n<3.828\cdot10^{103}$ bits. In the finite-dimensional proof,
if $p_\Omega=\Pr(\Omega)\ge n^{-2}$, Eqs.~\eqref{eq:post-leak}
and~\eqref{eq:rate-margin} give $m-\ell>10^{107}$ bits for the
state conditioned on $\Omega$, with the decision included in $T_0$.
If $p_\Omega<n^{-2}$, the weighted error is at most $p_\Omega$.
The protocol uses the same acceptance rule in both cases.
By Section~\ref{subsec:normal-states} the resulting weighted error
bound $\eps_{\rm tot}(n)<4\cdot10^{-384}$ holds for arbitrary normal states.

For honest use let $m_S=|\cS|$. Chebyshev's inequality gives
\[
 \Pr\{|m_S/(n\pi)-1|>10^{-30}\}\le10^{-72}.
\]
Condition on any sampled set with size in this range. Its triples
$(Z,A_*,Y)$ are independent with the honest law. By Chebyshev's
inequality and a union bound, the probability that any cell frequency
differs from its mean by more than $10^{-35}$ is at most
$204/(m_S10^{-70})<5\cdot10^{-60}$.
On the complementary good event the score sum divided by $n\pi$ differs
from $g_0$ by at most $75(10^{-30}+204\cdot10^{-35})<\eta$.
The empirical total variation distance is below $t=2\cdot10^{-33}$.
Couple the empirical and true triples with mismatch probability at most
$t$. Specifying the mismatch indicator and, on mismatch, the correct
symbol bounds the change of both the joint and side entropies by
$h_2(t)+t\log_2 204$ each. Twice this bound is below $10^{-30}$ bits.
The size fluctuation adds at most $10^{-30}$ to the normalized left side
of~\eqref{eq:cutoff} because $Z$ is binary. This fits within $\nu/2$.
The bin collision bound is below $10^{-60}$, giving total honest abort
probability below $10^{-58}$.

\subsection{Independent quantum repetitions}\label{subsec:product}

For a separate protocol take $\pi=1$ and
$\ell=\lfloor7\cdot10^{-25}n\rfloor$. Assume identical independent
quantum realizations, giving Eve a purifying reference per trial and
allowing joint processing. Identical product output statistics alone do
not impose this hypothesis. If $\E g(Y)<g_0-2\eta$, Hoeffding's inequality
bounds $p_\Omega$ by $\exp(-2n\eta^2/150^2)$. Otherwise the one-round
bound gives $H(Z\mid YE)\ge(g_0-2\eta)/\ln2$ in bits. On the
\emph{unconditioned} product state, the quantum asymptotic equipartition
bound~\cite[Corollary~4.10]{DFR} gives, for $\eps=n^{-2}$,
\[
 H^\eps_{\min}(Z^n\mid Y^n E^n)
 \ge n H(Z\mid YE)-2\log_2(5)\sqrt{n(1+4\log_2 n)} .
\]
The correction is uniform since $Z$ is binary. Run the entire discussion
virtually even on test failure, then restrict to $\Omega$ and successful
verification after extraction. The test is determined by $Y^n$.
The same leakage calculation gives a leading rate
$\Delta/2-2\eta/\ln2-\nu>7.06\cdot10^{-25}$, above the chosen target.
The finite-dimensional reduction can be applied to one trial and repeated
at fixed $n$ to preserve the product hypothesis. This proves the separate
claim for independent repetitions.

\subsection{Comparing the abort conventions}\label{sec:abort-comparison}
Return to the protocol of Theorem~\ref{thm:main}. Equation~\eqref{eq:security} weights the error by acceptance probability, whereas Eq.~(5) of Ref.~\cite{af} compares normalized states. We show that this difference disappears asymptotically for the random-input protocol on the \emph{causal} realizations of the exact product behavior $p_\star^{\times n}$. The realization itself may have memory.

Let $\delta_n=\Pr_{\rm hon}(F_{\rm acc}^{\,c})$. To compare the classical laws, condition on the independent random tapes of the two controllers, including coins used after data acquisition. This is a mathematical conditioning argument. The devices still receive only their current questions. The tapes fix all input words without using any recorded answers. For each such pair of words, the exact product assumption gives the honest joint distribution of the recorded answers. All subsequent controller records, messages and decisions are functions of these answers and the tapes. Averaging over the tapes therefore gives the same classical law for every realization in this class. In particular its abort probability is exactly $\delta_n$, which tends to zero by Section~\ref{sec:honest-success}. This equality of classical laws uses only the product answer statistics
for each input word and the independence of the tapes. Causality enters
when we apply Theorem~\ref{thm:main} to bound the error on acceptance.
The internal memories and reference states may differ.

For this comparison only, assign both parties the string $0^\ell$ on abort and retain the decision in $T$. Denote the resulting normalized state by $\widehat\rho$. The accept and abort blocks are orthogonal, so their trace norms add. On acceptance the contribution to the half trace norm is exactly~\eqref{eq:security}. On abort the reference and transcript have the same marginal on both sides, and the distance of the fixed agreed pair from the uniform agreed pair is $1-2^{-\ell}$. Consequently
\[
 \begin{aligned}
 \tfrac12\big\|\widehat\rho_{K_AK_BET}
       -\tau^{\rm eq}_\ell\otimes\widehat\rho_{ET}\big\|_1
 &=\eps_{\rm tot}(n)+(1-2^{-\ell})\delta_n\\
 &\le 3n^{-2}+n^{-3}+\delta_n\ \longrightarrow\ 0
 \end{aligned}
\]
uniformly on this class for sufficiently large $n$. The full trace norm in the convention of AFL is twice the displayed distance. This comparison preserves the random questions and the enforced order of the calls, so both capacity questions in Section~\ref{sec:scope} remain open. For a general sequential implementation the probability of abort may remain large, and we use~\eqref{eq:security}.

\section{One-sided key from the unfiltered Moroder family}\label{sec:moroder}

Motivated by Moroder et al.~\cite[p.~050404-5]{mor}, we ask whether
some unfiltered member of their two-qutrit PPT family yields key when
only Bob's quantum operations are trusted. We identify such a member
and include all filter attempts in the rate. Our argument leaves the key rate
of the state highlighted in Fig.~2 of Ref.~\cite{mor} undetermined.
Theorem~\ref{thm:main} applies to the state $\sigma_{k,v}$ obtained
on a successful filter outcome.

Write $\rho_{\rm M}(m_1,m_2)$ for the state in Eqs.~(15)--(21) of the
published version of Ref.~\cite{mor}, with
$m_3=\sqrt{(1-m_1^2-m_2^2)/2}$. Let $K_{\rm 1sDI}(\rho)$ be the supremum
of achievable rates per copy of the honest source state $\rho$ when Bob
has a trusted quantum laboratory and Alice's measurement device is
uncharacterized. The source remains untrusted for security. We use
the criterion~\eqref{eq:security} with all public preparation messages
included in the transcript. In this one-sided setting Bob can perform a
calibrated local filter and announce its successes before the parties
choose any measurement inputs.

\begin{corollary}[One-sided key from a member of the Moroder family]\label{cor:moroder}
Set $k=79\,999\,999\,999$ and $v=1/200\,000$ as in~\eqref{eq:params}. Define
\begin{equation}\label{eq:mor-parameters}
 D_k=5k^2+2k+5,\qquad
 (m_1,m_2,m_3)=\frac{(2,k+1,\sqrt2\,k)}{\sqrt{D_k}} .
\end{equation}
The unfiltered state $\rho_k=\rho_{\rm M}(m_1,m_2)$ is PPT entangled and satisfies
\begin{equation}\label{eq:mor-rate}
 K_{\rm 1sDI}(\rho_k)\ \ge\ 6p_{\rm s}\cdot10^{-85}
     \ >\ 5.33\cdot10^{-85}
 \qquad\text{bits per original pair},
\end{equation}
where $p_{\rm s}=[8k^2+4+2v(k+1)(k+2)]/(9k^2+3k+6)$.
The honest implementation uses the two bases of Alice in Ref.~\cite{mor}
with a relabeling and a coarse graining of outcomes.
\end{corollary}

\begin{proof}
\emph{Identification of the source.}
For every $k\ge2$ the parameters in~\eqref{eq:mor-parameters} satisfy
\[
 m_1^2+m_2^2+2m_3^2=1,\qquad
 1-m_1^2-m_2^2-m_1m_2=\frac{2(k-1)(2k+1)}{D_k}>0 .
\]
They therefore lie in the allowed domain. In the notation of
Section~\ref{sec:source}, the four normalized eigenvectors in Ref.~\cite{mor}
are $w_1,w_2,\sqrt{2/D_k}\,w_3,\sqrt{2/D_k}\,w_4$. Indeed the last two
vectors $w_3,w_4$ have squared norm $D_k/2$, and rescaling their three
coefficients gives $m_1,m_2,m_3$. Put $N_0=9k^2+3k+6$. For the common
denominator in the eigenvalues we obtain
\[
 d_{\rm M}=4-2m_1^2+m_1m_2-2m_2^2=\frac{2N_0}{D_k}.
\]
Using Eqs.~(20)--(21) and the normalization immediately below
Eq.~(21) in the published version of Ref.~\cite{mor}, we obtain
\[
 \begin{aligned}
 \lambda_3&=1/d_{\rm M}=D_k/(2N_0),\\
 \lambda_1&=1-(2+3m_1m_2)/d_{\rm M}=[4k^2-2(k+1)]/N_0,\\
 \lambda_2&=1-\lambda_1-2\lambda_3=3(k+1)/N_0 .
 \end{aligned}
\]
The two equal eigenvalues $\lambda_3$ multiply projectors
$(2/D_k)P_{w_3}$ and $(2/D_k)P_{w_4}$. It follows that
\begin{equation}\label{eq:mor-source}
 \rho_k=\frac{L_k}{N_0}=\sigma_{k,1/2}.
\end{equation}
This state is PPT by Proposition~\ref{prop:ppt}.

\emph{Filter and measurements.}
Bob uses the success and failure Kraus operators $K_v=\sqrt{2v}\,P+Q$
and $\sqrt{1-2v}\,P$, respectively. Their effects sum to $I$. By
\eqref{eq:source} and~\eqref{eq:mor-source},
\begin{equation}\label{eq:mor-filter}
 (I\otimes K_v)\rho_k(I\otimes K_v)^\dagger
       =\frac{N}{N_0}\,\sigma_{k,v}=p_{\rm s}\sigma_{k,v}.
\end{equation}
Taking the trace gives the stated success probability. At~\eqref{eq:params}
the filtered state gives $\mathcal I>0$ in~\eqref{eq:bell}. Since a local filter takes
every separable input to a separable state on success, $\rho_k$ is entangled.

In the notation of Ref.~\cite{mor}, Alice's first basis obeys
$(f_0,f_1,f_2)=(v_{3|1},v_{2|1},v_{1|1})$. Her second basis contains
$v_{1|2}=|0\rangle$. Keeping that outcome as $A=1$ and merging the
other two as $A=0$ gives precisely the binary measurement $\{P,Q\}$.
Bob uses the three click projectors of Section~\ref{sec:source} after success.

\emph{Preparation and honest acceptance.}
Start with $M$ pairs and fix $n_M=\lfloor Mp_{\rm s}-M^{2/3}\rfloor$
for sufficiently large $M$. Bob filters all his systems and publicly
announces the complete success pattern $H\in\{0,1\}^M$. Alice holds her
systems until this announcement. The parties abort if there are fewer
than $n_M$ successes. Otherwise they use the first $n_M$ successful
positions in their original order. Only now do they draw fresh inputs
and run the protocol of Theorem~\ref{thm:main} for $n_M$ calls.
The public preparation stage is complete before the isolation period
for these calls begins.

For the honest input $\rho_k^{\otimes M}$ the success count $|H|$
is binomial with mean $Mp_{\rm s}$ by~\eqref{eq:mor-filter}. Hoeffding's
inequality gives
\[
 \Pr_{\rm hon}(|H|<n_M)
 \le\Pr_{\rm hon}(|H|-Mp_{\rm s}\le -M^{2/3})\le e^{-2M^{1/3}} .
\] Conditional on any sufficient pattern, the selected
state is exactly $\sigma_{k,v}^{\otimes n_M}$. Honest acceptance therefore
tends to one.

\emph{Security including the public pattern.}
For an arbitrary strategy, fix any sufficient pattern $h$ of positive
probability. The post-filter state can depend on $h$ and can correlate
all selected systems, unused systems, device memories and Eve. Eve can
also process her information after learning $h$. All these dependencies
are allowed in the initial state and strategy of Theorem~\ref{thm:main}
at fixed $h$. The subsequent inputs and coins are fresh, and the same
isolation and timing conditions hold during the $n_M$ calls. Hence the
conditional error $\eps_h$, weighted by the probability of final
acceptance given $h$, satisfies the theorem's uniform bound. With
$T'=(H,T)$, the real and ideal accepted states are block diagonal in
$H$ and have the same actual marginal on $ET'$. The full error is thus
\[
 \eps_{\rm tot}^{(M)}
   =\sum_{h:\,|h|\ge n_M}\Pr(H=h)\,\eps_h
   \le 3n_M^{-2}+n_M^{-3},
\]
where $|h|$ counts successes. Aborted patterns contribute zero.
This step uses additivity of the trace norm on direct sums. It requires
no distributional assumption on the adversary's success pattern.

\emph{Rate per original pair.}
With $r=6\cdot10^{-85}$, the output length on acceptance obeys
$\lfloor r n_M\rfloor/M\to r p_{\rm s}$. For any fixed $R<r p_{\rm s}$
with $R>0$, the parties can truncate to $\lfloor RM\rfloor$ bits for
large $M$. Truncation preserves the ideal key form and is contractive
in trace distance. Taking the supremum over $R$ proves~\eqref{eq:mor-rate},
since $p_{\rm s}=0.888889999996296\ldots$.
\end{proof}

\section{Asymptotic optimization of the five-threshold bound}\label{sec:limits}

The normalized Bell score approaches one as the rare outcome becomes
less frequent. We now determine how much entropy the five thresholds
can certify in this regime. Throughout this section let $h=k^{-1/2}$,
$v\sim ch$ and fix $c,\theta>0$. Write
\[
 P_0=\frac c4,\qquad Q_0=\frac{3c}4,\qquad C_0=c+\frac2c,\qquad
 T_0=\frac32(1+\theta)P_0C_0 .
\]
By \eqref{eq:scale}, $y\sim P_0h^3$, $q-y\sim Q_0h$ and,
since $z=0$, $L\sim 2T_0h^4$.

\begin{proposition}\label{prop:sharp}
For the honest data \eqref{eq:data}, let $\Delta=\gain-\loss$ be the
surplus in \eqref{eq:gain} and \eqref{eq:loss}. Then
\begin{equation}\label{eq:optimum}
 \lim_{k\to\infty}h^{-25/7}
 \sup_{\substack{0<\alpha,\beta\le1\\2<u_1<\cdots<u_4}}\Delta
 =\frac{7P_0}{15}\left(\frac{8P_0}{15M}\right)^{8/7},
 \qquad
 M=\frac{2\sqrt{(8/3)T_0Q_0}}{\ln 2}(3\ln 2)^{1/8}.
\end{equation}
\end{proposition}

\begin{proof}
\emph{Achievability.}
For fixed positive $a,b,d_1,\ldots,d_4$, choose
\begin{equation}\label{eq:knot-scales}
 \alpha=ah^{4/7},\qquad \beta=bh^{10/7},\qquad
 u_i=2+d_i h^{-(i-1)/7}\quad(1\le i\le4).
\end{equation}
These choices are admissible for sufficiently large $k$. Write
$\xi=x/(\alpha y)\sim(C_0/a)h^{3/7}$. By~\eqref{eq:gain},
$\gain/(\alpha y)=(1+\xi)[1-h_2(\xi/(2+2\xi))]$.
The entropy term is $O(h^{3/7}|\ln h|)$ uniformly on compact
subsets of the positive parameter domain. Thus $\gain\sim aP_0h^{25/7}$.
Equation~\eqref{eq:disc} gives
\[
 B(0)\sim bQ_0h^{17/7},\qquad
 B(u_i)\sim\frac{T_0}{bd_i}h^{(17+i)/7}\quad(1\le i\le4).
\]
To track the slopes, put $w_i=2t_i-1$. Then $w_0=0$, $w_5=1$ and
$w_i=\alpha u_i/(1+\alpha u_i)$ for $1\le i\le4$.
Near $w=0$ the binary entropy at $(1+w)/2$ is
$1-w^2/(2\ln 2)+O(w^4)$. Hence
\[
 c_0\sim\frac{\alpha u_1}{\ln 2},\qquad
 c_i\sim\frac{\alpha u_{i+1}}{\ln 2}\quad(1\le i\le3),\qquad
 c_4\longrightarrow 2 .
\]
In fact $w_i=o(w_{i+1})$ for $1\le i\le3$, whereas the last
chord extends to $t_5=1$ and has limiting slope $-2$.
All five costs thus contribute at the same order, giving
\begin{equation}\label{eq:limiting-surplus}
 \lim_{k\to\infty}\frac{\Delta}{h^{25/7}}
 =aP_0-\frac{a^2}{2\ln 2}
 \left[b Q_0(2+d_1)+\frac{T_0}{b}
 \left(\frac{d_2}{d_1}+\frac{d_3}{d_2}+\frac{d_4}{d_3}
              +\frac{2\ln 2}{a d_4}\right)\right].
\end{equation}
The expansions hold uniformly on compact subsets of the positive
parameter domain.

At fixed $a,d_1$ the four terms in the inner parentheses have fixed
product $2\ln 2/(ad_1)$. Their sum is least when all four equal
$R=(2\ln 2/(ad_1))^{1/4}$. Set $d_i=d_1R^{i-1}$ and balance the
terms proportional to $b$ and $1/b$ by taking
$b^2=4T_0R/[Q_0(2+d_1)]$. Minimizing $(2+d_1)d_1^{-1/4}$ gives
$d_1=2/3$. The resulting expression $aP_0-Ma^{15/8}$ attains its
maximum at $a=(8P_0/(15M))^{8/7}$, giving the right-hand side of
\eqref{eq:optimum}.

\emph{Necessity of the scales.}
Consider any sequence of admissible choices with
$\Delta\ge\kappa h^{25/7}$ for a fixed $\kappa>0$. Below,
$\lesssim$ allows a constant independent of $k$ and of these choices,
and $\asymp$ denotes bounds in both directions. Concavity of
$h_2(t)+2t^2/\ln 2$ orders its successive secant slopes, starting
with the tangent at $1/2$. Subtracting the quadratic slopes yields
\begin{equation}\label{eq:slope-bounds}
 c_0\ge\frac{w_1}{\ln 2},\qquad
 c_i\ge\frac{w_{i+1}-w_{i-1}}{\ln 2}\quad(1\le i\le4).
\end{equation}
The chord bound $1-h_2(t)\le 2t-1$ on $[1/2,1]$ implies
$\gain\le\alpha y$, hence $\alpha\gtrsim h^{4/7}$.
Also $w_1\ge 2\alpha/(1+2\alpha)\gtrsim\alpha$. The cost at $i=0$
is $\alpha c_0[y+\beta(q-y)]/2$, so positivity of $\Delta$ forces
\[
 \beta\lesssim h^2/w_1=o(1),\qquad
 B(u_i)\gtrsim\frac{h^4}{\beta(u_i-2)}\quad(1\le i\le4),
\]
where the second estimate follows from \eqref{eq:disc}.

We first exclude $w_1>1/2$. In this case put $d'=1-w_1$ and
$l=\ln(e/d')$. The exact identity
$c_0/2=[1-h_2(d'/2)]/w_1$ implies $1-c_0/2\lesssim d'l$.
Moreover $c_1\gtrsim w_2>1/2$, $1-t_1=d'/2$ and
$1/u_1=\alpha d'/w_1\ge\alpha d'$. Keeping only the first two costs
therefore gives, for positive constants $C,C'$,
\[
 0<\Delta/\alpha
 \le C h^3d'l-C'\left(\beta h+\frac{\alpha h^4(d')^2}{\beta}\right).
\]
The two terms in parentheses sum to at least
$2\sqrt{\alpha}\,h^{5/2}d'$, so $\alpha\lesssim hl^2$.
It follows that $\Delta\lesssim h^4d'l^3=O(h^4)$, contradicting
the assumed lower bound for sufficiently small $h$.

Now let $j\ge1$ be the last index with $w_j\le1/2$. For
$1\le i\le j$ we have $1-t_i\ge1/4$ and $1/u_i\ge\alpha/(2w_i)$.
Bounding each cost by $\alpha y$ and using \eqref{eq:slope-bounds}
gives
\[
 \frac{w_{i+1}-w_{i-1}}{w_i}\lesssim\frac{\beta}{\alpha h}.
\]
At $i=1$ the left-hand side exceeds one. Thus each ratio
$w_{i+1}/w_i$ up to $j$ is $O(\beta/(\alpha h))$. Multiplying at
most four such ratios gives
\[
 \frac{1}{2w_1}<\frac{w_{j+1}}{w_1}
 \lesssim\left(\frac{\beta}{\alpha h}\right)^4,\qquad
 \alpha h w_1^{-1/4}\lesssim\beta\lesssim h^2/w_1 .
\]
Consequently $\alpha w_1^{3/4}\lesssim h$. Together with
$w_1\gtrsim\alpha\gtrsim h^{4/7}$ this forces
$w_1\asymp\alpha\asymp h^{4/7}$ and $\beta\asymp h^{10/7}$.
Each ratio is now $O(h^{-1/7})$, while their product is of order
$h^{-4/7}$. We must have $j=4$ and all four ratios of order
$h^{-1/7}$. Inverting the relation between $w_i$ and $u_i$ gives
$u_i\asymp h^{-(i-1)/7}$. Finally, retaining $u_1-2$ in the
estimate for $B(u_1)$ gives $u_1-2\gtrsim h w_2/\beta\asymp1$.

The rescaled parameters in \eqref{eq:knot-scales} therefore stay in
a compact subset of $(0,\infty)^6$. On every convergent subsequence
the limit is given by \eqref{eq:limiting-surplus}. Applying this to
choices within $o(h^{25/7})$ of the supremum proves the upper bound.
\end{proof}

At the Bell optimum $v=\sqrt{2/(k+1)}$ and $\theta=10^{-3}$, we
obtain $a\simeq0.01744539$, $b\simeq2.648826$, $R\simeq3.304201$
and
\[
 \Delta=(0.00287834324\ldots+o(1))\,k^{-25/14}.
\]
For $c=1$ at the same $\theta$, we find $a\simeq0.01686809$,
$b\simeq2.739482$ and a coefficient of $0.00196794328\ldots$.
For any fixed $c$ the coefficient scales as $(1+\theta)^{-4/7}$,
so at the Bell optimum its supremum over
fixed $\theta>0$ is $0.00287998765\ldots$. The test score contains
$1/\theta$ and requires strictly positive $\theta$.
Proposition~\ref{prop:sharp} establishes optimality only for the
specified five-threshold surplus.

\subsection{Sequential rate along the family}

\begin{corollary}\label{cor:sequential-rate}
For each sufficiently large fixed $k$, the sequential protocol admits
a positive asymptotic key rate. The achievable rates can be chosen
to satisfy $r_k=\Omega(k^{-81/14})$ bits per original trial.
\end{corollary}

\begin{proof}
Use the maximizing constants in \eqref{eq:knot-scales}.
The public score \eqref{eq:score} must be bounded on all labels,
including those with zero honest probability. For $1\le i\le4$,
$1-\beta+\beta(u_i-2)/6=O(1)$ and $c_i=O(h^{(4-i)/7})$.
Thus the coefficient of $L$ in each cost is
\[
 O\left(\frac{c_i\alpha}{\beta(u_i-2)}\right)=O(h^{-3/7}).
\]
The separate $z$ terms have bounded coefficients because
$\alpha\beta(1+u_i)=O(1)$. The coefficients at $i=0$ are also bounded.
Hence $G_{\max}=O(h^{-3/7})$ for fixed $\theta$. Moreover
$\sum_j c'_j=2-m_4\to4$, so the chord bound required by
Lemma~\ref{lem:sampling} holds for large $k$.

Choose the parameters of that lemma anew for each $k$. In nats put
$\eta=(\ln 2)\Delta/16$ and $\delta=\eta/16$. Take
\[
 C=4(G_{\max}+6),\qquad
 \sqrt{\pi}=\frac{\eta}{4(2\ln d+4)C}.
\]
Choose the lemma's cutoff $R\ge2$ large enough that
$5\ln 2/(R-1)\le\delta$, and then fix finite
$H_{\max},L_0,k_0,K_1$ as in \eqref{eq:sampling-parameters}.
Since $C\sqrt{\pi}\to0$, we may take $s>0$ sufficiently small
to meet the step size conditions of Lemma~\ref{lem:sampling} and
to have $2K_1\lambda\le\eta/4$. The penalty then satisfies
\[
 2C\sqrt{\pi}(\ln d+2)+4\delta+2K_1\lambda\le3\eta/4.
\]
Apply \eqref{eq:sampling-bound} with threshold $g_0-\eta$ and
use the reconciliation slack $\nu=\Delta/16$ in bits. As in
Section~\ref{sec:security}, the asymptotic entropy per original
trial after leakage is at least
\[
 \pi\left(\frac{\Delta}{2}-\frac{2\eta}{\ln 2}-\nu\right)
 =\frac{5\pi\Delta}{16}.
\]
This exceeds the target $r_k=\pi\Delta/4$ by $\pi\Delta/16$.
At fixed $k$ the strict margins allow sufficiently close rational
approximations to the classical probabilities and thresholds by continuity.
In particular, we may round the scores down and choose the acceptance
threshold just above $g_0-\eta$, still below the rounded honest mean.
Passing this test implies the original score inequality. Since
$\Delta\asymp h^{25/7}$ and $C=O(h^{-3/7})$, we have
$\pi=\Omega(h^8)$ and $r_k=\Omega(h^{81/7})$.
The block length tends to infinity at each fixed $k$. The proof
provides no uniform finite-block estimate as $k$ increases.
\end{proof}

\section{Discussion}\label{sec:discussion}
An honest source with zero distillable entanglement can support a device-independent secret key. The source in Theorem~\ref{thm:main} distributes one pair of qutrits per use. The security argument places no bound on the dimension of an alternative implementation and no constraint on its partial transpose. What is certified is a binary discrimination bound for a particular ensemble. This suffices without identifying the state or the individual measurements.

Three features account for the difference between the Bell violation and the final key rate. First, the nearly optimal relative Bell score is carried by a very rare event. Second, the secret advantage is a small difference between Alice's predictive gain and Eve's possible gain. Third, the sampling proof uses a low density of public disclosures to accommodate memory. The last cost is absent in the product calculation of Section~\ref{subsec:product}. Neither the block length nor the rates are intended as experimental targets.

It remains open how far one can increase the sampling density while keeping a proof for a single pair of devices with memory. Two further questions concern the behavior $p_\star$ itself. First, is $\Kafl(p_\star,\hat x,\hat y)$ positive for some fixed pair? The extra axial measurement in Appendix~\ref{sec:axis} and the averaged effect in Section~\ref{sec:private-bit} illustrate different difficulties in replacing the private choice by one question. Second, if Bob retains his private choice among three inputs, can one prove a positive rate uniformly over unrestricted joint block measurements? Even exact product statistics leave a timing issue, as Section~\ref{sec:causal} illustrates. The operational counterexample uses the ability to draw each question after the preceding answers are final.

\section*{Acknowledgements}
The author acknowledges support from the European Union through the CHIST-ERA MoDIC project and
from the Hungarian National Research, Development and Innovation Office (NKFIH) under Grant
Nos. 2023-1.2.1-ERA\_NET-2023-00009 and K145927.

\endgroup
\appendix
\begingroup
\linespread{1.00}\selectfont
\setlength{\abovedisplayskip}{5pt plus 1pt minus 1pt}
\setlength{\belowdisplayskip}{5pt plus 1pt minus 1pt}
\setlength{\belowdisplayshortskip}{4pt plus 1pt minus 1pt}
\section{A complete two-qubit example}\label{sec:qubit}
We give a protocol for~\eqref{eq:qubit} to illustrate how single-round secrecy and agreement imply a positive asymptotic rate using the same sampling argument. The constants are chosen for a short proof.

\subsection{A linear score from the CHSH test}
Let $B$ and $\xi-B$ denote the two subnormalized states of Eve when Alice measures $A_0$, with $\tr\xi=1$. The maximum absolute correlation with a binary guessing observable is
\[
 D=\|2B-\xi\|_1=\max_{-I\preceq G\preceq I}|\langle A_0 G\rangle|.
\]
Set $c=\langle C_A C_B\rangle$ and $S=S_{\rm CHSH}$. Equation~\eqref{eq:anti} and $S^2\le4(1+c)$ give
\[
 D^2\le 1-c^2\le 2(1-c)\le 2\sqrt2(2\sqrt2-S).
\]
Here $|S|\le2\sqrt2$ follows directly from $\mathcal B^2$. Since $2D\le 1+D^2$, we obtain
\begin{equation}\label{eq:qubit-tent}
 1-D\ \ge\ \sqrt2\,S-\tfrac72 .
\end{equation}

The full chord in~\eqref{eq:chord} is at least $(\ln2)(1-D)$ for these blocks at the distinguished label. Indeed, the interpolation through the five thresholds lies below the coarser interpolation of $d_B(t)$ through $0,1/2,1$ by convexity. The latter gives $2\tr B-4d_B(1/2)=1-\|2B-\xi\|_1$ bits. This comparison also holds after multiplying the blocks by their common generation weight.

Let the controllers choose $x\in\{0,1\}$ and $y\in\{0,1,2\}$ independently and uniformly in each slot. On $(0,2)$ the potential public label is $y_*$ and Alice's sign, encoded as a bit, is private. Bob keeps his own sign. On all other pairs the potential label gives both questions and both signs $a,b\in\{-1,1\}$, and the private symbol is fixed. There are $d=21$ labels. Define the score on the four CHSH question pairs by
\[
 g(x,y,a,b)=(\ln 2)\left[\sqrt2\,(-1)^{xy}ab-7/8\right]\qquad (y=0,1).
\]
Give score zero to the other labels. Its mean is $(\ln2)(\sqrt2\,S-7/2)/6$, with the generation factor $1/6$ in~\eqref{eq:qubit-tent}. Thus the full chord on the entire record is at least the mean score. This calculation holds after any common filter and on each prefix by the argument of Section~\ref{sec:records}. It verifies~\eqref{eq:causal} for this new alphabet and score.

\subsection{Positive rate against sequential devices}
Use the thresholds in~\eqref{eq:params} and~\eqref{eq:knots} only for the entropy bound. Here $G_{\max}<2$ and $g_0=(\ln2)/12$. In~\eqref{eq:sampling-numbers} change $C$ to 32, $\pi$ to $10^{-12}$ and $\eta$ to $(\ln2)/120$. The conditions in~\eqref{eq:sampling-parameters} hold, since the total penalty is below $3.3\cdot10^{-4}$ nats. Draw the sample after the calls. At the selected positions the controllers exchange their input labels and reveal both signs only on tests. They pad their respective words by zeros off the selected $(0,2)$ positions. They require the threshold in~\eqref{eq:test} with the new constants.

With the honest source the two padded strings agree exactly, so the parties skip the bin message. Alice sends a fresh public seed and a $\lceil3\log_2 n\rceil$-bit two-universal tag of her word. Bob checks the tag against his word and announces the decision. On acceptance Alice sends a fresh independent seed for two-universal extraction from the respective words. The law of large numbers gives honest acceptance tending to one.

If the probability $p_\Omega=\Pr(\Omega)$ of passing parameter estimation is at least $n^{-2}$, Lemma~\ref{lem:sampling} and the leakage calculation of Section~\ref{sec:security} leave at least
\[
 n\pi\,\frac{g_0-2\eta}{\ln 2}-O_s(\log n)
 =\frac{n\pi}{15}-O_s(\log n)
\]
bits of smooth min-entropy on $\rho\mid\Omega$, including the verification decision in the public transcript. Applying the verification and extraction argument of Section~\ref{sec:security} with the roles interchanged proves~\eqref{eq:security} at $r=\pi/16>0$. If $p_\Omega<n^{-2}$, the weighted error is at most $p_\Omega$. This example uses only one pure two-qubit state in the honest implementation and does not rely on the PPT construction.

\section{A realization with a predictable axial outcome}\label{sec:axis}

Suppose Bob adds a fourth question with click effect $P=|0\rangle
\langle0|$. The following result explains why the protocol uses
the three original tests for generation.

\begin{proposition}\label{prop:axis}
For every honest source of Section~\ref{sec:source}, a quantum
realization reproduces the full table of two Alice questions and
four Bob questions while allowing a classical reference to predict
Bob's axial answer with certainty.
\end{proposition}

\begin{proof}
Write $r=y/p$, $u=q-y$, and denote the axial click probability and
its conditional value given $A=1$ by
\[
 B=\frac{F(k+2)}{N},\qquad f=\frac{F}{4+F},
\]
respectively. By \eqref{eq:assemblage} the trit is uniform and
independent of the axial answer. For each original test $j$, the
joint trit--click probability vanishes at $i=j$ and equals $q/2$
at each of the other two outcomes. We will preserve this symmetry
in both constructions below. A useful bound from \eqref{eq:data} is
\[
 \frac{u}{1-p}
 =\frac{v}{1+v}\frac{4k^2+2(k+1)^2}{8k^2+2v(k+1)^2}
 \le\frac13\frac{4+2(3/2)^2}{8}=\frac{17}{48}.
\]

If $r\le2/3$, sample the binary answer and axial answer according to
their joint law, together with an independent uniform trit. On test
$j$, never click when the trit equals $j$. Otherwise click with
probability $3r/2$ if $A=1$ and $3u/[2(1-p)]$ if $A=0$.
The preceding bound ensures feasibility. All answers can be drawn
in advance and copied to the reference.

Suppose now that $r>2/3$, precisely the violating region of
\eqref{eq:bell} on this table. Put $d'=2(1-r)$ and $w=p/d'$.
With probability $w$ distribute the state
\[
 \sqrt{1-d'}\,|00\rangle+\sqrt{d'/2}\,(|11\rangle-|22\rangle).
\]
Alice uses $Q$ for $A=1$ and keeps the trit basis of
Section~\ref{sec:source}. Projecting onto trit outcome $i$ gives
Bob the unnormalized vector $\zeta_i/\sqrt3$, where
$\zeta_i=\sqrt{1-d'}\,e+\sqrt{d'}\,\mathbf t_i$ is a unit vector and $\mathbf t_i$
is the planar vector of that section. He uses the click projector
$I-P_{\zeta_j}$ for test $j$. The overlap is one on a match and
$1-3d'/2$ off the diagonal. Conditional on $A=1$ his state is
$Q/2$, and on $A=0$ it is $P$. The corresponding click probabilities
are $1-d'/2=r$ and $d'$. The branch therefore supplies all of $p,y$
and contributes $w(1-d')d'=p(1-d')$ to $u$. Its axial answer is an
independent classical coin of bias $f$.

On the remaining branch set $A=0$ and predetermine a uniform trit.
Use an independent axial coin of bias $(B-wf)/(1-w)$. On a match
give no click, and otherwise click with probability
\[
 \frac{3[u-p(1-d')]}{2(1-w)} .
\]
This restores the missing contribution to $u$. The total axial
probability is $B$ and the joint probability of $A=1$ and an axial
click is $wd'f=pf$. The trit is uniform in each branch, so the
mixture also reproduces the trit--axis law.
The reference holds the branch label and the axial coin.

It remains to check the probabilities. Direct substitution yields
\[
 \frac1{d'}=\frac{(1+v)[2+v(k+1)]}{4+2v+2v^2(k+1)}
 \le k+2.
\]
Thus $wf=F/(Nd')\le B$ and $w(1-f)=4/(Nd')\le1-B$ since
$k+2\le 1+2k^2$. Substituting \eqref{eq:data}, the condition
$r>2/3$ requires $vk>4+2v^2(k+1)$, in particular $k\ge4$. Hence
\[
 w\le\frac{(k+5)(k+2)}{8k^2}\le\frac{54}{128}.
\]
Finally $u/y=(3k^2+2k+1)/(k+2)>3/2$ implies $u>p$, and
$u\le17/48<2(1-w)/3$. Both coin biases and the off-diagonal click
probability lie in $[0,1]$.
\end{proof}

\clearpage
\endgroup
\section{Reproducing the finite certificate}\label{sec:verification}
From the directory containing the manuscript, run the ancillary program
with Python 3.10 or later and assertions enabled.
\begin{verbatim}
python3 anc/check_ppt.py
\end{verbatim}
The program uses only the standard library. The file
\texttt{anc/README.txt} describes the checks and
\texttt{anc/expected\_output.txt} gives a reference run.
The program verifies all 30 Born probabilities, the scores of all 34 public
labels and the finite estimates below. It reconstructs $\rho_k$ from its
spectral data and verifies~\eqref{eq:mor-filter} entry by entry. Comparisons
use exact arithmetic. The operator inequalities for arbitrary devices
require the proofs in the text.

For~\eqref{eq:params} the program works in $\mathbb Q(\sqrt2,\sqrt3,\sqrt5)$ with $\sqrt v=\sqrt5/1000$. To compute a binary logarithm, factor out a power of two to leave $w\in[1,2)$. The next digit is $b=\mathbf{1}\{w^2\ge 2\}$. Replace $w$ by $w^2/2^b$ and repeat. We normally use 520 fractional bits to certify 200 binary digits. For the two contributions to $\ec$, 960 fractional bits certify 640 digits to resolve the ceiling in $L_{\rm bin}$ at $n=10^{192}$. For $\ln2$ use $\sum_{j=1}^m2^{-j}/j$ with remainder bounded by $2^{-m}/(m+1)$ for $m=220$.

The resulting intervals satisfy
\[
 \begin{aligned}
 \operatorname{width}(\Delta)&<9\cdot10^{-74},\\
 1.4909931\cdot10^{-24}&<W-\ec-\loss<1.4909932\cdot10^{-24},\\
 7.06636\cdot10^{-85}&<R_{\rm sec}<7.06637\cdot10^{-85}.
 \end{aligned}
\]
The program also recomputes the gain and all five costs using the series in the proof of Proposition~\ref{prop:margin}. Each of the 99 terms is rounded down to a multiple of $2^{-350}$. The upper endpoint accounts for all rounding errors and the series remainder. The program checks that the two resulting intervals for $\Delta$ intersect.

\paragraph{Checking the original Bell experiment.}
For Table~\ref{tab:vb-raw} the program scales the blocks by $6884$ and extends the arithmetic by $\sqrt7,\sqrt{131},\sqrt{3257}$. It reads diagonal spectra directly. Otherwise it removes zero roots of the characteristic polynomial and verifies sign changes in disjoint open intervals, one per remaining degree. Exact bisection and the logarithm bounds above certify all rounded entries. All four QBER blocks and both binary entropy formulas are checked independently.

\paragraph{From the numerical checks to the protocol.}
The program checks the rounded scores and the values of $g_0$ and $\ec$ in
Appendix~\ref{sec:protocol-steps}. For $n=10^{192}$ it prints both integer
row counts. The interval for $n\pi(\ec/2+\nu)$ has width below $4\cdot10^{-60}$
and its fractional part lies in $(0.67284,0.67285)$. Both endpoints
therefore give the same ceiling. The last two rows below use this $n$.
The entropy surplus refers to the finite-dimensional estimate before
the limit in Section~\ref{subsec:normal-states}.

\begin{center}\small
\renewcommand{\arraystretch}{1.1}
\begin{tabular}{@{}ll@{}}
\toprule
Quantity & Check\\
\midrule
Source and measurements, Eqs.~\eqref{eq:source}--\eqref{eq:data}
  & $\sigma^{T_B}=\sigma$, rank four, $z=0$\\
Bell witness, Eq.~\eqref{eq:bell}
  & $\mathcal I/p>0.99997$\\
Entropy surplus, Eq.~\eqref{eq:gap}
  & $\Delta>1.49098\cdot10^{-24}$ bits\\
Full chord, Eq.~\eqref{eq:chord}
  & $\sum_i c'_i<4.12$\\
All possible public scores, Eq.~\eqref{eq:score}
  & $G_{\max}<75$ nats\\
Right side of the constraint on $\eta$ in~\eqref{eq:sampling-parameters}
  & $<7.648\cdot10^{-27}$ nats\\
One-sided rate per original pair, Eq.~\eqref{eq:mor-rate}
  & $6\cdot10^{-85}p_{\rm s}>5.33\cdot10^{-85}$ bits\\
Excess over the extraction length, Eq.~\eqref{eq:post-leak}
  & $m-\ell>10^{107}$ bits if $p_\Omega\ge n^{-2}$\\
Honest abort, Section~\ref{subsec:finite}
  & $\Pr_{\rm hon}(F_{\rm acc}^{\,c})<10^{-58}$\\
\bottomrule
\end{tabular}
\end{center}

\clearpage
\section{The DIQKD protocol through error verification}\label{sec:protocol-steps}
\begingroup
\linespread{1.00}\selectfont
\setlength{\abovedisplayskip}{5pt plus 1pt minus 1pt}
\setlength{\belowdisplayskip}{5pt plus 1pt minus 1pt}
\setlength{\abovedisplayshortskip}{2pt}
\setlength{\belowdisplayshortskip}{4pt}
\newcommand{\protocolstep}[2]{\par\addvspace{8pt}\noindent
  {\sffamily\bfseries\color{ink}Step #1\quad #2}\par\nobreak\noindent\ignorespaces}
Alice reconstructs Bob's raw word by reverse reconciliation. We stop at
verification. Sections~\ref{sec:records}--\ref{sec:security} give the complete protocol
and security proof for Theorem~\ref{thm:main}.

\protocolstep{1}{Fix the parameters and schedule}
Fix $n$, the schedule and all answer and decoding deadlines.
Section~\ref{subsec:finite} uses $n=10^{192}$ at $r=6\cdot10^{-85}$ bits per
input pair. Use the parameters from~\eqref{eq:params},
\eqref{eq:sampling-numbers} and Section~\ref{subsec:public-discussion}.
\[
\begin{gathered}
 k=79\,999\,999\,999,\qquad v=\alpha=5\cdot10^{-6},\qquad
 \beta=5\cdot10^{-8},\qquad \theta=10^{-3},\\
 (u_0,u_1,u_2,u_3,u_4)=(0,11/4,21,480,12500),\\
 \pi=10^{-60},\qquad \eta=10^{-26}\ \text{nats},\qquad
 \nu=10^{-26}\ \text{bits}.
\end{gathered}
\]
The trusted classical controllers draw fresh, mutually independent coins,
jointly independent of the entire prior state of the laboratories and Eve,
including hidden histories. The laboratories remain isolated during
acquisition. Public discussion begins in Step~6.

\protocolstep{2}{Prepare the systems before acquisition}
All systems are included in the initial state shared by the untrusted source,
devices and Eve. Each device accesses its local systems, may keep memory and
receives only its current question. The honest source supplies an independent
copy of the two-qutrit PPT state~\eqref{eq:source} per slot. Security requires
no dimension bound or trusted filter.

\protocolstep{3}{Choose the questions and record the answers}
In each slot Alice privately selects a mode as follows. Independently, Bob
draws $j$ uniformly from $\{0,1,2\}$ in every mode and records a click
($C=1$) or a no-click ($C=0$).
\begin{center}
\small
\begin{tabular*}{.96\linewidth}{@{\extracolsep{\fill}}lcll@{}}
\toprule
Alice's mode & Probability & Alice's question & Alice's answer\\
\midrule
Generation $\mathsf G$ & $1/2$ & Binary & $A\in\{0,1\}$\\
Binary test $\mathsf B$ & $1/4$ & Binary & $A\in\{0,1\}$\\
Ternary test $\mathsf T$ & $1/4$ & Ternary & $i\in\{0,1,2\}$\\
\bottomrule
\end{tabular*}
\end{center}
If a valid answer has not arrived by the deadline, the controller records
zero and ignores late replies. \emph{Alice uses the same binary input, timing, deadline, validation rule
and fallback $A=0$ in generation and binary tests.} Both answers are
final before either controller draws the next question. Every slot counts.

For the honest measurements, let $\phi_a=120^\circ a$ for $a=0,1,2$.
Alice uses $|0\rangle\langle0|$ for $A=1$ and the basis $(f_i)_i$ for
her ternary question. Bob uses $|r_j\rangle\langle r_j|$ for $C=1$, where
\[
 f_i=\frac{(1,\sqrt2\cos\phi_i,\sqrt2\sin\phi_i)^\top}{\sqrt3},
 \qquad
 r_j=\frac{(1,-\sqrt v\cos\phi_j,\sqrt v\sin\phi_j)^\top}{\sqrt{1+v}} .
\]

\protocolstep{4}{Set local pass flags}
Alice sets $J$ in generation. Bob sets $K$ in every slot without
knowing Alice's mode. The flags stay private until sampling. Independent
local coins give
\[
 \Pr(J=1\mid A,\mathsf G)=
 \begin{cases}1&A=1,\\ \beta&A=0,\end{cases}
 \qquad
 \Pr(K=1\mid C)=
 \begin{cases}1&C=0,\\ \alpha&C=1.\end{cases}
\]

\protocolstep{5}{Prepare Bob's prospective bit}
In every slot, without knowing Alice's mode or $J$, Bob sets $U=1$ on a
click and draws a fresh fair bit on a no-click. In generation Alice keeps
$A$ as private side information. For the analysis of these slots, set
$\wt=U$ if $J=K=1$ and $\wt=\perp$ otherwise. Bob learns which selected
bits to use only in Step~6. Repeat Steps~3--5 for all $n$ slots.

\newpage
\protocolstep{6}{Draw the sample and disclose the selected records}
After all answers, flags and prospective bits are fixed, Alice draws the
mask independently of the records, devices and Eve. Each position enters
$\cS$ with probability $\pi$, independently of every other position.
She announces $\cS$ and the mode at each selected position.
The controllers use an authenticated public channel with fixed timing and
padding, including predetermined dummy messages after abort. The devices
receive no feedback. Their memories remain isolated, including during any
later reuse.

The mode determines Alice's question. On selected tests the parties
announce Bob's input $j$ and both answers. On selected generation slots
Alice announces $J$ and Bob announces $K$. Bob forms the following
$n$-bit word in the original slot order.
\begin{center}
\small
\begin{tabular*}{.98\linewidth}{@{\extracolsep{\fill}}lll@{}}
\toprule
Position & Public label $Y_t$ & Entry $(Z_{\cS})_t$\\
\midrule
Selected generation & $(\mathsf G,J,K)$ & $U$ if $J=K=1$, otherwise $0$\\
Selected binary test & $(\mathsf B,j,A,C)$ & $0$\\
Selected ternary test & $(\mathsf T,j,i,C)$ & $0$\\
Outside $\cS$ & No record disclosed & $0$\\
\bottomrule
\end{tabular*}
\end{center}
There are $4+12+18=34$ labels. Sending the mode first reveals part of the
same label. The mask identifies omitted positions, so the public data are
exactly $(\cS,Y_{\cS})$. Both parties know all prescribed zeros. Only Bob
needs to know the retained bits at this stage.

Bob never announces $j$ in generation. Neither party sends a generation
outcome as a separate field. The flags can nevertheless change Eve's
posterior distribution of $j$, and $J=0$ implies $A=0$ while $K=0$
implies $C=1$. The proof conditions on both flags. All omitted records
stay private.

\protocolstep{7}{Compute the public score and test the sample}
\textbf{Numerical precision in Steps 7 and 8.}
The decimal scores and all values marked $\simeq$ are illustrative.
Use the exact formulas for the scores, $g_0$, $\ec$, the matrix dimensions
and the decoding cutoff. Section~\ref{subsec:public-discussion} gives
certified comparisons and Appendix~\ref{sec:verification} verifies the
finite example.

For each selected slot $t$, compute $g(Y_t)$ from~\eqref{eq:score}.
On tests it is $-(\ln 2)\loss(\widehat x,\widehat y,\widehat q,\widehat z)/2$
with the linear form in~\eqref{eq:loss}. The factor $4$ compensates for the
binary test probability. The factor $12$ accounts for the ternary test and
the specified input $j$ because $z$ is a sum over three settings.
\begin{center}
\small
\begin{tabular*}{.98\linewidth}{@{\extracolsep{\fill}}lcr@{}}
\toprule
Selected event & $(\widehat x,\widehat y,\widehat q,\widehat z)$ & Score in nats\\
\midrule
Generation, $J=K=1$ & $(0,0,0,0)$ & $\ln 2$\\
Other generation & $(0,0,0,0)$ & $0$\\
Binary test, $(A,C)=(1,0)$ & $(4,0,0,0)$ & $-0.0741645716845564$\\
Binary test, $(A,C)=(1,1)$ & $(0,4,4,0)$ & $-6.87490547026641\cdot10^{-11}$\\
Binary test, $(A,C)=(0,1)$ & $(0,0,4,0)$ & $-3.43745273513321\cdot10^{-18}$\\
Ternary test, $i=j$ and $C=1$ & $(0,0,0,12)$ & $-74.1645716887050$\\
All other tests & $(0,0,0,0)$ & $0$\\
\bottomrule
\end{tabular*}
\end{center}
In the honest law the double-pass probability is $W$ per generation
slot and $W/2$ per input pair. Fix $g_0=(\ln 2)(W-\loss)/2$ from this
law before the experiment. The parties test the public event in~\eqref{eq:test},
\[
 \Omega=\left\{\sum_{t\in\cS}g(Y_t)\ge n\pi(g_0-\eta)\right\}.
\]
They abort if $\Omega$ fails. The threshold uses the expected sample
size $n\pi$. An empty sample fails
since $g_0>\eta$. The second $\eta$ in the entropy estimate of
Section~\ref{sec:security} comes from~\eqref{eq:sampling-bound} and does
not enter this test.

\newpage
\protocolstep{8a}{Reconstruct Bob's word by reverse reconciliation}
On $\Omega$, use the exact honest cost $\ec=H_{\rm hon}(\wt\mid A,J,K)$
in bits per generation slot, computed in Section~\ref{sec:private-bit}.
Tests and generation slots without a double pass give prescribed zeros. Thus the
cost per sampled position is $\ec/2$.

Bob draws a uniform binary matrix $M_{\rm bin}$ independently of all
previous data and systems. Its dimensions are $L_{\rm bin}\times n$, where
\[
 L_{\rm bin}=\left\lceil n\pi(\ec/2+\nu)\right\rceil .
\]
He sends its public seed and $s_{\rm bin}=M_{\rm bin}Z_{\cS}$.
Both matrices in Step~8 act on the padded $n$-bit word over $\mathbb F_2$.

Alice uses $A_*=A$ in generation and a third, dummy symbol on tests.
She looks for a unique $n$-bit word $\widehat Z$ with the prescribed
zeros satisfying
\[
 M_{\rm bin}\widehat Z=s_{\rm bin},\qquad
 |\cS|H_{\rm emp}(\widehat Z\mid A_*Y)\le n\pi(\ec/2+\nu/2).
\]
In~\eqref{eq:cutoff} the empirical law uses only positions in $\cS$ and
base-two logarithms. Its left side uses the observed size $|\cS|$ and is
defined as zero for an empty sample. By the agreed deadline Alice fixes
her unique candidate or privately records failure for zero or multiple
candidates. She sends no readiness or failure message.

\protocolstep{8b}{Verify agreement}
At the scheduled time after the deadline, regardless of Alice's private
search result, Bob independently draws a uniform binary matrix $M_{\rm tag}$
with $n$ columns and $L_{\rm tag}=\lceil3\log_2 n\rceil$ rows. He sends its
seed and $t_{\rm tag}=M_{\rm tag}Z_{\cS}$. Alice always returns exactly one
bit on $\Omega$. She accepts precisely when decoding succeeded and
$M_{\rm tag}\widehat Z=t_{\rm tag}$. Otherwise both parties abort.

Since Alice's candidate is fixed before the new seed, Section~\ref{subsec:public-discussion}
gives the joint bound
\[
 \Pr(F_{\rm acc}\land\widehat Z\ne Z_{\cS})\le 2^{-L_{\rm tag}}\le n^{-3}.
\]
Conditioning on acceptance need not preserve this bound. On acceptance Alice
holds $\widehat Z$ and Bob holds $Z_{\cS}$. These verified raw words are
not yet secret keys.

\paragraph{Precision check for the finite example.}
For orientation, the exact formulas give
\[
\begin{aligned}
 W&\simeq4.99998125021095950183470586518\cdot10^{-8},\\
 g_0&\simeq1.73286145321815790402038864547\cdot10^{-8}\ \text{nats},\\
 \ec&\simeq4.99998125021095758690567617913\cdot10^{-8}\ \text{bits}.
\end{aligned}
\]
For example, truncating $g_0$ and $\ec$ to $1.7328614532\cdot10^{-8}$
and $4.9999812502\cdot10^{-8}$ would lower them by about
$1.81579\cdot10^7\eta$ and $1.09576\cdot10^7\nu$, respectively.
The first substitution would lower the public threshold below the one
used in the proof. The second would put the decoding cutoff divided by
$n\pi$ about $5.47879\cdot10^{-20}$ bits below the honest mean $\ec/2$.

On the good event of Section~\ref{subsec:finite}, the normalized empirical
cost of the true word differs from $\ec/2$ by less than $2\cdot10^{-30}$
bits. The truncated cutoff would exclude that word. At $n=10^{192}$ the
honest acceptance probability for this truncated rule would therefore be
at most $10^{-72}+5\cdot10^{-60}+n^{-3}$, since acceptance on the good
event would require a wrong word to pass verification. For the exact rule the honest
abort probability is below $10^{-58}$.
\endgroup

\clearpage
\begingroup
\small\raggedright

\endgroup
\end{document}